\documentclass[11pt, a4paper]{article}
\usepackage{jcappub, bm}
\title{The Robustness of Analytic Marginalization in Cosmology}
\author[a]{Tianke Zhuang,}
\author[a]{Otavio Alves,}
\author[a]{Jiaming Pan,}
\author[a]{and Dragan Huterer}
\affiliation[a]{Department of Physics and Leinweber Institute for Theoretical Physics, University of Michigan,\\
450 Church Street, Ann Arbor, MI 48109, U.S.A.}
\emailAdd{tiankezh@umich.edu}
\emailAdd{oalves@umich.edu}
\emailAdd{jiamingp@umich.edu}
\emailAdd{huterer@umich.edu}

\abstract{Marginalization over the nuisance parameters is becoming increasingly important with increasing complexity of modeling in cosmological analyses. While numerical marginalizations that use Markov chain Monte Carlo type methods are now standard, large parameter spaces that need to be sampled require nontrivial computing resources, may take significant wall-clock time to produce converged results, and are particularly cumbersome in cases when repeated analyses with varying assumptions need to be carried out. Here we explore the application of analytic marginalization to cases when the likelihood is non-Gaussian, and hence the method is not exact. Using synthetic likelihoods, we demonstrate that analytic marginalization gives accurate results even in highly non-Gaussian cases that we study. As a worked example, we apply analytic marginalization to a realistic BAO likelihood, determining the BAO peak location from a noiseless synthetic galaxy-clustering power spectrum, and find that analytic marginalization over  $\sim$10 nuisance parameters leads to a highly accurate recovery of the peak-location parameters and their errors relative to full numerical results.}

\usepackage{fullpage}
\usepackage[top=2cm, bottom=4.5cm, left=2.5cm, right=2.5cm]{geometry}
\usepackage{amsmath,amsthm,amsfonts,amssymb,amscd,bm}
\usepackage{lastpage}
\usepackage{enumerate}
\usepackage{fancyhdr}
\usepackage{mathrsfs}
\usepackage{xcolor}
\usepackage{graphicx}
\usepackage{listings}
\usepackage{hyperref}
\usepackage{physics}
\usepackage[shortlabels]{enumitem}
\usepackage[super]{nth}
\usepackage{caption}
\usepackage{subcaption}

\newcommand{\pa}[1]{\left(#1\right)}
\newcommand{\spa}[1]{\big(#1\big)}
\renewcommand{\sb}[1]{\left[{#1}\right]}
\newcommand{\cb}[1]{\left\{{#1}\right\}}

\newcommand{\g}{\gamma}
\newcommand{\fr}{\frac}
\newcommand{\p}{\phi}
\renewcommand{\th}{\theta}
\newcommand{\D}{\Delta}
\renewcommand{\d}{\delta}
\renewcommand{\a}{\alpha}
\newcommand{\s}{\sigma}
\newcommand{\eps}{\epsilon}
\newcommand{\Od}{\mathcal{O}}
\newcommand{\Md}{\mathcal{M}}
\newcommand{\Ld}{\mathcal{L}}
\renewcommand{\b}{\beta}
\newcommand{\Ph}{\Phi}
\newcommand{\bs}{\boldsymbol}
\newcommand{\dets}{\vert\bs{\Sigma}\vert}
\renewcommand{\Re}{\mathbb{R}}

\begin{document}

\maketitle

\section{Introduction}

One is often interested in the posterior probability distributions in one or more cosmological quantities regardless of the values of other cosmological or nuisance parameters. To do so, one integrates --- marginalizes --- over the latter set of parameters; this procedure is ubiquitous in cosmological data analyses.

Performing the marginalization numerically is computation-heavy, however. The integration over the nuisance parameters is in principle be straightforward, as the marginalization in the Markov Chain Monte Carlo (MCMC) output simply corresponds to considering only the weights for parameters that are \textit{not} being marginalized over. The difficulty, however, is that the marginalized parameter space to be sampled may be large.  For example, in the Year-3 cosmology parameters by the Dark Energy Survey (DES Y3; \cite{DES:2021wwk}), there are a total of 32 parameters. Of those, 25 are nuisance parameters that describe potential systematic biases but do not carry information about the fundamental cosmology. Even though some of the nuisance parameters have fairly constraining priors, sampling of the full parameter space is nevertheless computationally challenging. Many similar examples exist in other areas of cosmology.

The alternative to varying the nuisance parameters is to analytically marginalize over them. Here, a mathematical operation (one of a number of them, as described further in forthcoming sections) replaces the need to sample the larger parameter space, and can lead to massive speedup. The mathematics behind analytic marginalization, in the context of cosmology, has been laid out and explored before \cite{Bridle:2001zv,Taylor:2010pi}. Recent work also applies some of these techniques to forecasted Stage-IV large-scale structure surveys \cite{Hadzhiyska:2023wae}. However, from the past work on the subject it is not yet clear just how general is the analytic marginalization, especially in cases where the posteriors to be marginalized are not Gaussian. 

Our goal here is to stress-test the analytic marginalization algorithm. We seek to answer two questions. First, we wish to quantitatively explore how non-Gaussian could the probability distribution be in order for the analytic marginalization to return accurate results (relative to the full, numerical marginalization). Second, we wish to find out how many derivative evaluations per nuisance parameter (which are required for the analytic marginalization) --- and therefore what kind of compute overhead --- one needs to implement in order for the method to produce accurate results. Because we are effectively going to first principles and seek a pedagogical and clear, yet quantitative, understanding of the method, we will not concentrate on current or future data (as Ref.~\cite{Hadzhiyska:2023wae} does). Rather, we will illustrate our findings on a number of case studies with probability distributions that can be tuned to vary from being Gaussian to very non-Gaussian. 

This paper is organized as follows. In Sec.~\ref{sec:overview}, we review the analytic marginalization formula, discuss the choice of the point about which the log-likelihood is expanded, and describe how priors on the nuisance parameters enter. In Sec.~\ref{sec:implementation}, we compare analytic and numerical marginalization for a set of synthetic two- and three-dimensional likelihoods, including heavy-tailed ones, and summarize the conditions under which the former produces accurate results. In Sec.~\ref{sec:bao_case_study}, we apply the analytic marginalization algorithm outlined in Ref.~\cite{Taylor:2010pi} to a realistic baryon acoustic oscillation (BAO) likelihood from Ref.~\cite{Pan2024}, and compare the results to those of traditional MCMC. In Sec.~\ref{sec:cost}, we quantify the computational cost of the method using automatic differentiation, with a mock likelihood that shares the structure of the BAO likelihood. We conclude in Sec.~\ref{sec:conclusion}. In Appendices \ref{sec:appendix_a}--\ref{sec:appendix_studentt}, we present further details, mostly analytic derivations of results used in the main body of the paper.

\section{Overview of Analytic Marginalization}
\label{sec:overview}

\subsection{The analytic marginalization formula}
\label{sec:formula}

Contrary to numerical marginalization which integrates the likelihood function over the nuisance parameter subspace to obtain the distribution of cosmological parameters, analytic marginalization Taylor-expands the exponent of the likelihood function to write the marginalized likelihood as a function of the first and second derivatives of the full likelihood with respect to the nuisance parameters. Ref.~\cite{Taylor:2010pi} outlines the algorithm we adopt here. 

Consider an arbitrary likelihood function $L(\Ph)=\exp(-\Ld(\Ph)/2)$, where $\Ph\equiv(\theta,\phi)$ consists of 
\begin{itemize}[noitemsep]
    \item $M$ cosmological parameters $\theta$ and 
    \item $N$ nuisance parameters $\phi$.
\end{itemize}
We wish to marginalize over the nuisance parameters $\phi$ to obtain a likelihood function of cosmological parameters only, $L(\th)$. We assume that the log-likelihood, $\Ld(\Ph)$, could be approximated by a second-order Taylor expansion:
\begin{align}
\label{eq:TaylorExpand}
    \Ld(\Ph)&\approx\Ld_0+\d\Ph^\mu\Ld_\mu+\frac{1}{2}\d\Ph^\mu\d\Ph^\nu\Ld_{\mu\nu},
\end{align}
where $\Ld=-2\ln{L}$; $\Ld_0=\Ld(\Phi_0)$ for some $\Phi=\Phi_0$; $\Ld_\mu=\partial_\mu\Ld|_{\Phi_0}$ is the gradient of $\Ld$ with respect to $\Phi$ evaluated at $\Phi_0$, and $\Ld_{\mu\nu}=\partial_\mu\partial_\nu\Ld|_{\Phi_0}$ is the Hessian with respect to $\Phi$ evaluated at $\Phi_0$. Then analytic marginalization allows us to obtain the marginalized likelihood via:
\begin{equation}
\label{eq:analytic_marg}
    \Ld\pa{\theta}=\Ld_0-\frac{1}{2}\Ld_\a\left[\Ld^{\a\b}\right]^{-1}\Ld_\b+\ln\det\frac{1}{2}\Ld_{\a\b}.
\end{equation}
The replacement of indices from ($\mu,\nu$) to ($\a, \b$) is to signify that only derivatives with respect to $\phi$ are relevant here, given that we are not varying $\theta$. A pedagogical derivation of \autoref{eq:analytic_marg} is presented in \autoref{sec:appendix_a}.

By construction, analytic marginalization produces the exact marginalized likelihood when applied to Gaussian distributions. This is straightforward to verify by observing that for a generic Gaussian distribution, the log-likelihood is of the form: $$\Ld(x_i)\propto \sum_{ij}a_{ij}x_ix_j,$$ which implies that the second-order expansion of the log-likelihood is exact. Therefore analytic marginalization via \autoref{eq:analytic_marg} would also produce the exact marginalized likelihood. In fact, we expect analytic marginalization to be exact for any parameters that are of second order or lower in the log-likelihood. Such parameters will be denoted as \textbf{quadratic parameters} in the subsequent text. Note here that a quadratic parameter could be coupled to other cosmological parameters (i.e., $y$ is considered a quadratic parameter in $\Ld(x,y)\propto xy^2$). We numerically test this hypothesis in Sec.~\ref{sec:implementation} and a theoretical verification of this prediction is outlined in \autoref{sec:appendix_b} and \autoref{sec:appendix_c}.

\begin{figure}[t]
    \centering
    \includegraphics[width=0.75\linewidth]{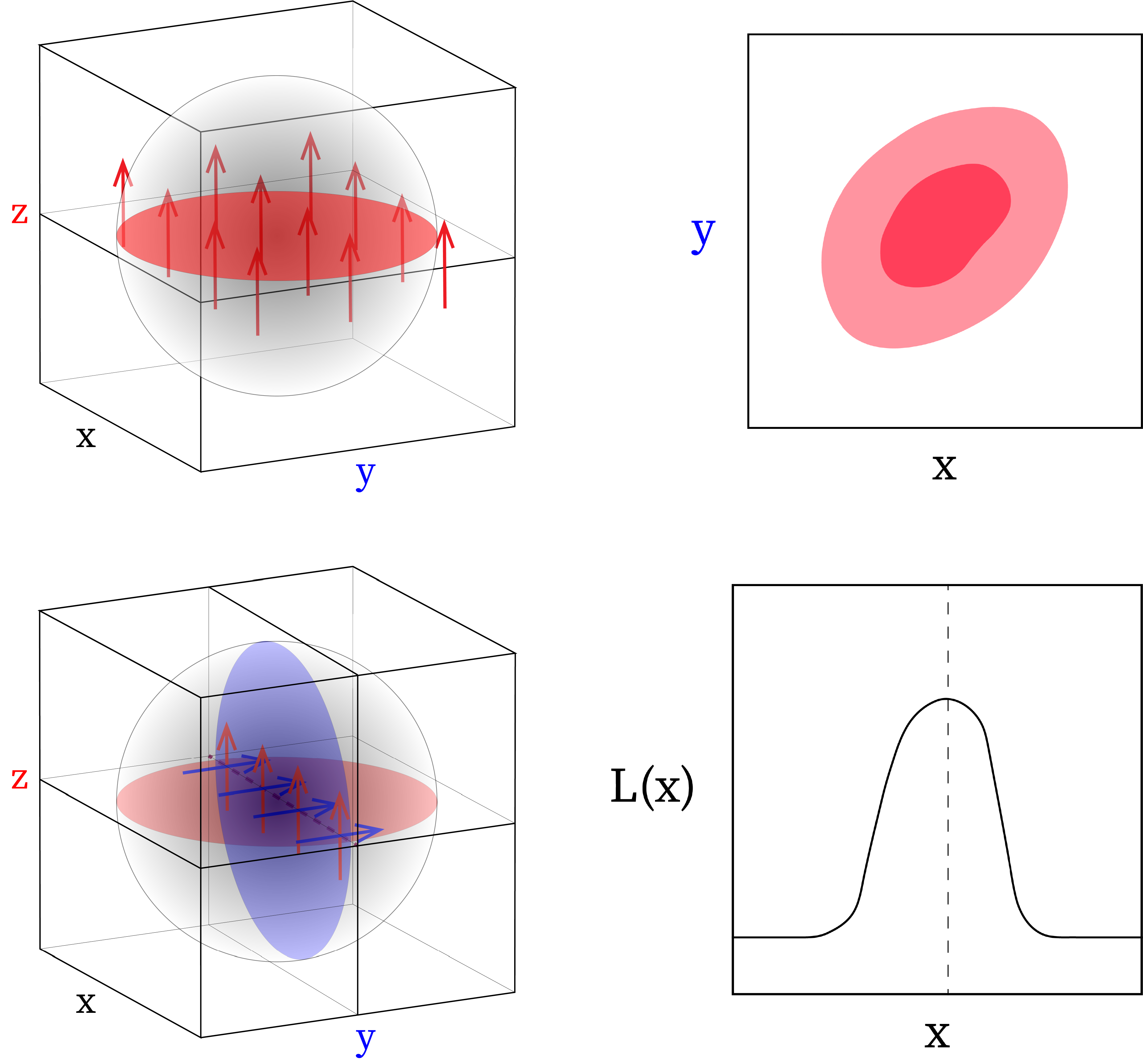}
    \caption{Illustration of marginalization in three dimensions. We consider a likelihood  with three parameters $L(x,y,z)$ (grey volumes in the panels on the left). From that, we can marginalize over the parameter $z$ (top left panel) to obtain the marginalized likelihood in the $x$--$y$ plane (top right panel). Alternatively, we can marginalize over both $y$ and $z$ (bottom left panel) to be left with the marginalized likelihood in $x$ (bottom right panel).}
    \label{fig:schematic_marginalization}
\end{figure}

Analytic marginalization greatly reduces computational cost compared to numerical marginalization, where $L(\theta,\phi)$ needs to be evaluated at a large number of points for numerical integration to converge to the true marginalized likelihood. Since analytic marginalization makes use of the local first and second derivatives of the full log-likelihood with respect to the nuisance parameters, one only needs to evaluate the likelihood function along the nuisance parameter subspace to estimate the local derivatives and therefore the marginalized likelihood. \autoref{fig:schematic_marginalization} shows a schematic of the computational implementation of this process. 

\subsection{Choice of expansion point}
\label{sec:expansion_point}

\autoref{eq:analytic_marg} holds for any expansion point $\phi=\phi_0$, and its geometric meaning shows why this choice matters. At fixed $\theta$, the second-order expansion of \autoref{eq:TaylorExpand}, $\Ld_{\rm quad}$, is a parabola in $\phi$ fitted to the value, slope and curvature of $\Ld$ at $\phi_0$. Completing the square (\autoref{sec:appendix_a}) shows that its minimum lies at
\begin{equation}
\label{eq:newton_step}
    \phi_\ast^\a=\phi_0^\a-\sb{\Ld^{\a\b}}^{-1}\Ld_\b ,
\end{equation}
one Newton--Raphson step (hereafter Newton step) away from $\phi_0$, where it takes the value $\Ld_\ast\equiv\Ld_0-\fr{1}{2}\Ld_\a\sb{\Ld^{\a\b}}^{-1}\Ld_\b$, the first two terms of \autoref{eq:analytic_marg}. Each expansion point therefore \emph{predicts} a Gaussian for the likelihood slice, $\exp\spa{-\Ld_{\rm quad}/2}$, centered on $\phi_\ast$, with its height set by $\Ld_\ast$ and its covariance, $\Sigma_\ast=2\sb{\Ld^{\a\b}}^{-1}$, set by the curvature at $\phi_0$. \autoref{eq:analytic_marg} is the area under this predicted Gaussian, with the log-determinant term accounting for its width. Analytic marginalization is accurate when the predicted Gaussian matches the slice where the slice carries most of its probability.

We can identify two natural choices of the expansion point $\phi_0$:
\begin{itemize}[noitemsep]
    \item \textbf{The fiducial value}, $\phi_0=\phi_{\rm fid}$: a fixed point independent of $\theta$, for instance the center of the nuisance-parameter prior or a previous best fit. Expanding about the fiducial value means the derivatives are evaluated at a known point, and no search is required.
    \item \textbf{The conditional maximum}, $\phi_0=\hat\phi(\theta)\equiv\mathrm{arg\,min}_\phi\,\Ld(\theta,\phi)$: the most probable nuisance-parameter values at fixed $\theta$. There $\Ld_\a=0$, and \autoref{eq:analytic_marg} reduces to
    \begin{equation}
    \label{eq:laplace}
        \Ld(\theta)=\Ld\pa{\theta,\hat\phi(\theta)}+\ln\det\fr{1}{2}\Ld_{\a\b}\big|_{\hat\phi(\theta)} ,
    \end{equation}
    which is the Laplace approximation to the marginal likelihood~\cite{Tierney01031986}: the profile likelihood $\Ld(\theta,\hat\phi)$, corrected by the volume of the nuisance-parameter distribution at fixed $\theta$. The price is that $\hat\phi(\theta)$ must be located at every $\theta$; we discuss this in \autoref{sec:cost_condmax}.
\end{itemize}

For quadratic parameters the choice of expansion point is immaterial as the second-order expansion is exact: $\Ld_{\rm quad}=\Ld$ for every $\phi_0$, so either choice of expansion point will return the exact marginalized likelihood. We show this explicitly in \autoref{sec:appendix_b} for a multivariate Gaussian expanded at $\phi_0=0$. An example of such parameters are the BAO broadband coefficients $a_{\ell,i}$ that we discuss in \autoref{sec:bao_case_study}, these coefficients enter the likelihood linearly and are therefore quadratic in $\mathcal{L}$.

For non-quadratic parameters, the marginalized results depend on where the expansion is made. Specifically, at the conditional maximum, the slope vanishes and the curvature is that of the peak, so the predicted Gaussian sits on the peak of the slice. On the other hand at a fiducial value in the tail of the slice, the prediction depends on the slope and curvature there. When the curvature changes along the slice, as it does for heavy-tailed likelihoods whose log-likelihood flattens away from the peak, the parabola fitted in the tail is too flat: the predicted Gaussian is too wide, the Newton step overshoots the peak, and the Gaussian is too tall. We illustrate this overshoot, which occurs for non-Gaussian likelihoods, in \autoref{fig:schematic_expansion_point} of \autoref{sec:appendix_studentt_geometry}. Further into the tail, $\Ld_{\a\b}$ at $\phi_{\rm fid}$ is no longer positive definite, no Gaussian can be predicted, and \autoref{eq:analytic_marg} is undefined. At a non-degenerate conditional maximum, $\Ld_{\a\b}$ is positive definite by construction. We examine both choices in \autoref{sec:implementation}, for parameters entering the log-likelihood beyond second order (\autoref{sec:2d_nonquadratic} and \autoref{sec:3d_nonquadratic}) and for heavy-tailed likelihoods (\autoref{sec:heavy_tails}).

\subsection{Priors on the nuisance parameters}
\label{sec:priors}

So far we have considered marginalization of the likelihood alone, in this section we discuss the case when the nuisance parameters carry a prior, $\pi(\phi)$, so numerical  marginalization means integrating the posterior $L(\theta,\phi)\,\pi(\phi)$ instead. Let us write the prior in the same form as the likelihood, $\pi(\phi)\propto\exp\spa{-\Ld_\pi(\phi)/2}$, so it simply becomes an additional term in the log-likelihood, $\Ld\to\Ld+\Ld_\pi$ in \autoref{eq:analytic_marg}. We consider two forms of priors.

\paragraph{Gaussian priors.} For a Gaussian prior with mean $\mu$ and covariance $C_\pi$, $\Ld_\pi=(\phi-\mu)^{\rm T}C_\pi^{-1}(\phi-\mu)$ up to some normalization constant (which is independent of $\phi$ so it drops out of the marginalized likelihood). This term is quadratic in $\phi$ so its second-order expansion is exact, and it contributes to the gradient and Hessian at the expansion point $\phi_0$ as
\begin{equation}
\label{eq:prior_grad_hess}
    \Ld_\a\to\Ld_\a+2\sb{C_\pi^{-1}(\phi_0-\mu)}_\a, \qquad
    \Ld_{\a\b}\to\Ld_{\a\b}+2\sb{C_\pi^{-1}}_{\a\b}.
\end{equation}
Many earlier works in analytic marginalization such as Ref.~\cite{Bridle:2001zv,Taylor:2010pi,DAmico:2020pybird} adopt this form when dealing with Gaussian priors. When we apply the analytic marginalization framework, Gaussian priors have the following properties. First, the inclusion of a Gaussian prior does not change which parameters are quadratic, so analytic marginalization over a quadratic parameter remains exact. Second, if the expansion point is chosen at the prior mean, $\phi_0=\mu$, then the inclusion of a prior only changes the Hessian and amounts to adding the constant matrix $2C_\pi^{-1}$ to $\Ld_{\a\b}$, at no additional computational cost.

\paragraph{Top-hat priors.} An unbounded flat prior becomes a multiplicative constant in \autoref{eq:analytic_marg} and drops out of the marginalized likelihood. A top-hat prior, $\phi_{\rm min}\leq\phi\leq\phi_{\rm max}$, truncates the integral if $\left(\phi_{\rm min},\phi_{\rm max}\right)$ lie within the region of significant probability mass defined in \autoref{sec:expansion_point}. For a single nuisance parameter, introducing this top-hat prior adds to \autoref{eq:analytic_marg} the term
\begin{equation}
\label{eq:prior_truncation}
    -2\ln\cb{\fr{1}{2}\sb{\mathrm{erf}\pa{\fr{\phi_{\rm max}-\phi_\ast}{\sqrt{2}\,\s_\ast}}-\mathrm{erf}\pa{\fr{\phi_{\rm min}-\phi_\ast}{\sqrt{2}\,\s_\ast}}}}, 
\end{equation}
where $\s_\ast^2=2/\Ld_{\p\p}$ is the variance of the Gaussian approximation, as Ref.~\cite{Bridle:2001zv} has outlined. Since $\phi_\ast$ generally depends on $\theta$, this term does not reduce to a constant offset and can reshape the marginalized likelihood. This means that even for quadratic parameters, analytic marginalization with \autoref{eq:analytic_marg} is only exact when $\left(\phi_{\rm min},\phi_{\rm max}\right)$ is wide compared to the conditional width of each slice. Where the bounds are not physically motivated, the truncation can be avoided altogether by replacing the bounded flat prior with a wide Gaussian prior, in which case \autoref{eq:analytic_marg} remains exact for quadratic parameters, and the prior does not contribute to the shape of the marginalized likelihood. Wide Gaussian priors are adopted in Ref.~\cite{DESI:2024BAOgal} for the broadband parameters of the DESI BAO analysis and to approximate flat priors in Ref.~\cite{Holm:2023priors}. In this work, the synthetic likelihoods of \autoref{sec:implementation} carry no prior on the nuisance parameters, and we discuss the priors of the BAO analysis in \autoref{sec:bao_case_study}.

\section{Synthetic case studies}
\label{sec:implementation}

We aim to study how well analytic marginalization models the true (numerically evaluated) marginalized likelihood, as well as how efficient it is as compared to numerical marginalization. To achieve this, we apply the aforementioned algorithm to some theoretically-generated likelihood functions and compare the results to those generated from numerical marginalization. We also investigate the number of likelihood evaluations needed for analytic marginalization to reasonably reconstruct the true marginalized likelihoods. The number of likelihood evaluations serves as a proxy for us to approximate the difference in computation time between analytic and numerical marginalization.

In this section, we present test cases with highly non-Gaussian likelihoods in 2D and 3D parameter spaces, and compare the results of analytical marginalization with exact, numerical marginalization.

\subsection{Non-quadratic nuisance parameters in 2D likelihoods}
\label{sec:2d_nonquadratic}

We begin our analysis with a 2D log-likelihood $\Ld(x,y)$.  We adopt the functional form
\begin{equation}
\label{eq:2d_like}
    \Ld\pa{x,y}=x'^2+y'^2+\pa{\a x'^2+\b y'}^2, 
\end{equation}
where we introduced the coefficients $\a$ and $\b$, and
\begin{align}
    \label{eq:2D_theta}
    x'\pa{x,y} &= x\cos\theta+y\sin\theta, \\
    y'\pa{x,y} &= -x\sin\theta+y\cos\theta,
\end{align}
with $\th$ being another coefficient.
The coefficient $\a$ introduces distortions to the otherwise Gaussian distribution via coupling of the $x'$ and $y'$ parameters, $\b$ changes the width of the distribution of $y'$ relative to $x'$, and the coordinate transformation allows us to rotate the likelihood surface in the $xy$-plane, and hence create correlations between $x$ and $y$. We will focus on the marginalization over $y$, in which $\partial_y\Ld(x)$ and $\partial^2_y\Ld(x)$ are computed, for four sets of coefficients:
\begin{enumerate}
    \item \textbf{Uncorrelated Gaussian distribution:} $\a=0,\,\b=4,\,\th=0$, $x$ and $y$ are both quadratic parameters;
    \item \textbf{Correlated Gaussian distribution:} $\a=0,\,\b=4,\,\th=0.7$, $x$ and $y$ are both quadratic parameters;
    \item \textbf{Smiley face distribution:} $\a=-4,\,\b=4,\,\th=0$, only $y$ is a quadratic parameter;
    \item \textbf{Tilted smiley face distribution:} $\a=-4,\,\b=4,\,\th=0.7$, $x$ and $y$ are not quadratic parameters.
\end{enumerate}
Recall from \autoref{sec:overview} that a quadratic parameter is one entering the log-likelihood at second order or lower, so that the second-order expansion underlying \autoref{eq:analytic_marg} is exact in that parameter. This is a statement about how the parameter appears in $\Ld$ rather than about the shape of the distribution: the prefactors multiplying it may depend arbitrarily on the remaining parameters, so a quadratic parameter may be strongly coupled to non-quadratic ones, and marginalizing over it may leave a marginalized likelihood that is itself far from Gaussian. 

\begin{figure}[t]
    \centering
    \includegraphics[width=\linewidth]{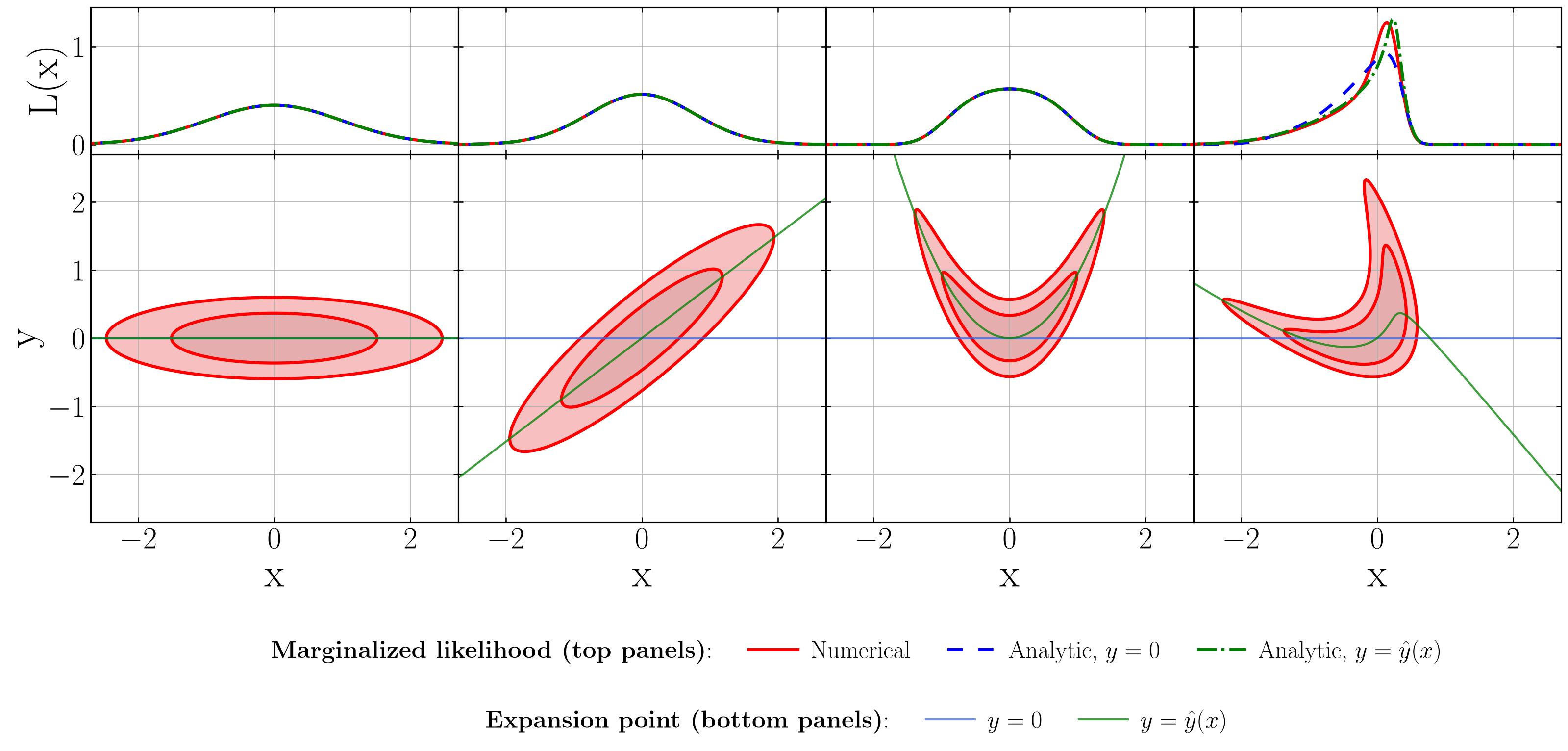}
    \caption{Results of numerical and analytic marginalization over $y$ for the four likelihoods representative of the class of likelihood functions studied in \autoref{eq:2d_like}. Each column is one choice of coefficients, all with $\b=4$: from left to right, the uncorrelated Gaussian ($\a=0,\,\th=0$), the correlated Gaussian ($\a=0,\,\th=0.7$), the smiley face ($\a=-4,\,\th=0$) and the tilted smiley face ($\a=-4,\,\th=0.7$). \textbf{Top row:} marginalized likelihood $L(x)$; numerical marginalization is plotted in red, analytic marginalization expanded about the fiducial value $y_{\rm fid}=0$ in blue dashed lines, and analytic marginalization expanded about the conditional maximum $\hat y(x)$ in green dash-dotted lines. \textbf{Bottom row:} full likelihood distributions $L(x,y)$ with their 68\% and 95\% contours, together with the two expansion points, $y=0$ (thin blue line) and $\hat y(x)$ (thin green line). For the first three distributions $y$ is a quadratic parameter and all three curves coincide; for the fourth one (the tilted smiley face) the two choices of expansion point give different results.}
    \label{fig:2d_catalog_marg_y}
\end{figure}

We compare the marginalized likelihood calculated using numerical and analytic means. 
For this case study, we sample $300\times 300$ equally spaced points in the $xy$-plane to marginalize over $y$ both numerically and analytically. For analytic marginalization, we compare the two choices of expansion point introduced in \autoref{sec:expansion_point}: the fiducial value $y_{\rm fid}=0$, and the conditional maximum $\hat y(x)$, which we locate at each $x$ with a grid search followed by a few Newton steps. The results are summarized in \autoref{fig:2d_catalog_marg_y}. With any quadratic parameter, as in the case with the Gaussian distributions and the smiley-face distribution, analytic marginalization over that parameter produces the exact marginalized likelihood, and the two choices of expansion point give identical results since $\Ld_{\rm quad}=\Ld$ for any expansion point. With a non-quadratic parameter, as in the case with the tilted smiley face, the analytically marginalized likelihood deviates from the exact marginalized likelihood, and the result now depends on where the expansion is constructed: expanding about $y_{\rm fid}=0$ underestimates the sharp peak of $L(x)$ and shifts its mean by $0.08\s$, whereas expanding about $\hat y(x)$ recovers the peak, with a shift in the mean of $0.02\s$.

To elaborate on how the accuracy of analytic marginalization, and its dependence on the expansion point, change as the nuisance parameter becomes increasingly non-quadratic, we fix $\a=-4$ and $\b=4$ and rotate the smiley face by varying $\th$ continuously from $0$ to $\pi/2$. At $\th=0$, $y$ is a quadratic parameter and analytic marginalization over $y$ is exact. As $\th$ increases, $y$ enters the log-likelihood at increasingly higher order: the prefactor of $y^4$ in \autoref{eq:2d_like} is $\a^2\sin^4\th$, which is largest at $\th=\pi/2$. At this angle $x'=y$ and $y'=-x$, so that $\Ld=x^2+y^2+\pa{\a y^2-\b x}^2$, which is the $\th=0$ smiley face under $\pa{x,y}\to\pa{y,-x}$. At fixed $x$ this is a quartic in $y$ with two minima for $x<-1/32$, so the likelihood slice is bimodal there. Marginalizing over $y$ at $\th=\pi/2$ is therefore equivalent to marginalizing the untilted smiley face over its non-quadratic parameter $x$, and the sweep in $\th$ interpolates between the two cases.

We quantify the agreement between the analytically marginalized likelihood, $L_{\rm ana}(x)$, and the exact marginalized likelihood, $L_{\rm num}(x)$, with three quantities, each of which vanishes for perfect agreement: the shift in the mean in units of the standard deviation of the exact marginalized likelihood, $\Delta\mu/\s_{\rm num}\equiv\pa{\mu_{\rm ana}-\mu_{\rm num}}/\s_{\rm num}$; the fractional difference in the standard deviation, $\Delta\s/\s_{\rm num}\equiv\pa{\s_{\rm ana}-\s_{\rm num}}/\s_{\rm num}$; and the Hellinger distance~\cite{Hellinger1909}
\begin{equation}
\label{eq:hellinger}
    H=\sb{1-\int dx\,\sqrt{L_{\rm num}(x)\,L_{\rm ana}(x)}}^{1/2},
\end{equation}
which ranges from $0$ for identical distributions to $1$ for distributions with no overlap. All three quantities are computed over the central $99.9\%$ of $L_{\rm num}(x)$, with both distributions normalized to unity over that range, so that the far tails do not dominate the comparison.

\begin{figure}[t]
    \centering
    \includegraphics[width=\linewidth]{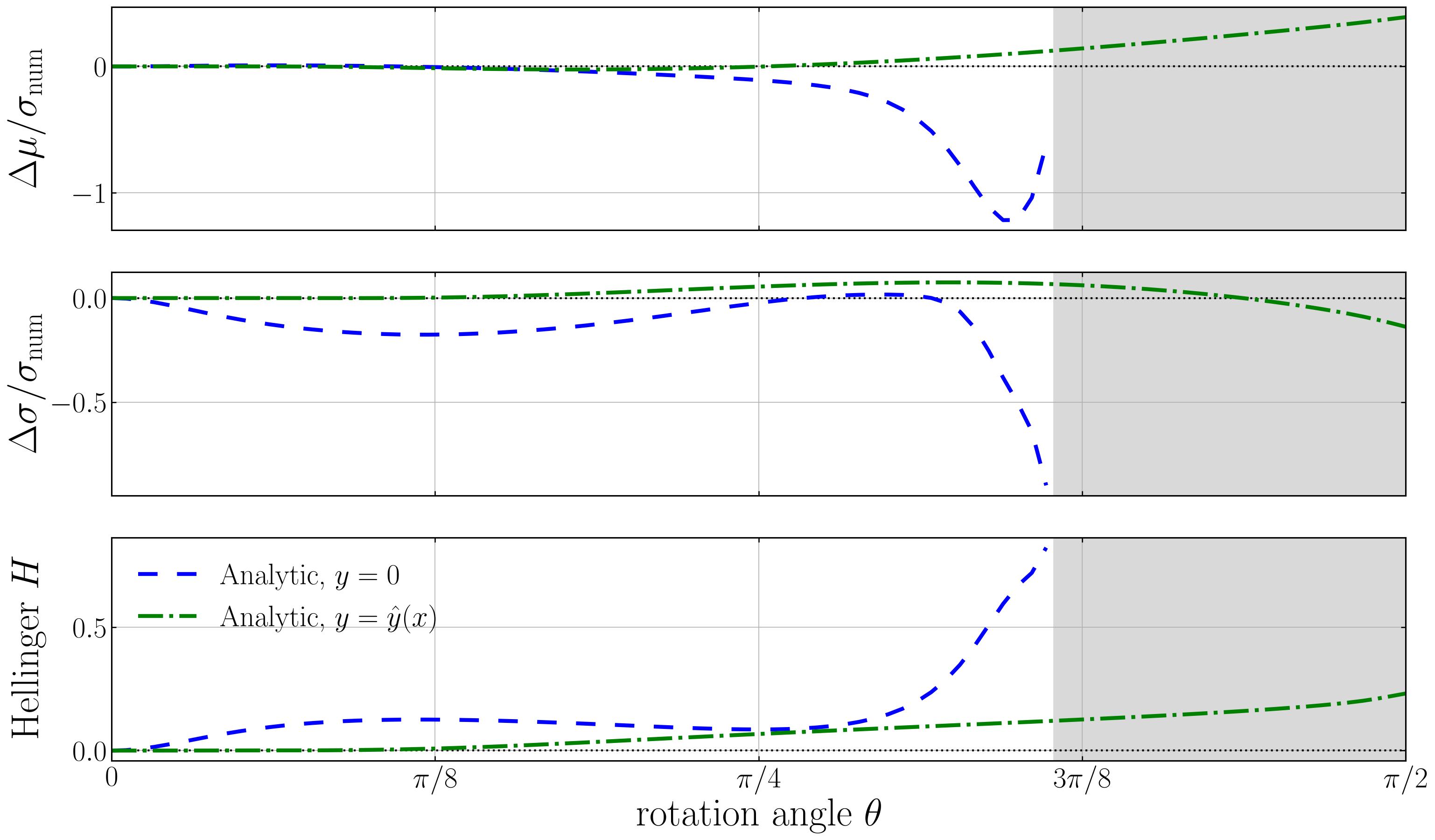}
    \caption{Comparison of the two analytically marginalized likelihood $L_{\rm ana}(x)$ to the exact, numerically marginalized $L_{\rm num}(x)$ for the smiley-face distribution ($\a=-4,\,\b=4$) rotated by an angle $\th$ in the $xy$-plane (\autoref{eq:2D_theta}). At $\th=0$, $y$ is a quadratic parameter; at $\th=\pi/2$, marginalizing over $y$ is equivalent to marginalizing the untilted smiley face over $x$. We compare the two choices of expansion points that the analytic method can adopt: about the fiducial value $y_{\rm fid}=0$ (blue dashed) or about the conditional maximum $\hat y(x)$ (green dash-dotted). \textbf{Top:} shift in the mean in units of the exact standard deviation, $\Delta\mu/\s_{\rm num}$. \textbf{Middle:} fractional difference in the standard deviation, $\Delta\s/\s_{\rm num}$. \textbf{Bottom:} Hellinger distance $H$ defined in \autoref{eq:hellinger}. All three quantities are computed over the central $99.9\%$ of $L_{\rm num}(x)$, and the dotted horizontal lines at zero mark perfect agreement. In the shaded region, $\Ld_{yy}\leq0$ at $y=0$ over a range of $x$ carrying more than $0.1\%$ of $L_{\rm num}(x)$, so the expansion about $y_{\rm fid}$ is undefined.}
    \label{fig:y_choice_comp}
\end{figure}

The results are shown in \autoref{fig:y_choice_comp}. When expanding about $\hat y(x)$, the analytically marginalized likelihood gradually deviates from the numerically marginalized results as $\th$ increases: over the full range of angles, the mean is shifted by at most $0.4\s_{\rm num}$, $|\Delta\s/\s_{\rm num}|\leq0.14$, and $H\leq0.23$. Expanding about $y_{\rm fid}=0$ is less accurate already at small angles, where it underestimates the width of $L(x)$, reaching $\Delta\s/\s_{\rm num}\approx-0.18$ around $\th\approx\pi/8$, and it breaks down rapidly beyond $\th\approx1$: the mean is shifted by up to $1.2\s_{\rm num}$ and $H$ exceeds $0.5$. For $\th\gtrsim1.15$, $\Ld_{yy}$ evaluated at $y_{\rm fid}=0$ becomes negative over a range of $x$ so the Gaussian integral underlying \autoref{eq:analytic_marg} does not exist and the analytic marginalization is undefined (shaded region in \autoref{fig:y_choice_comp}). This is the failure mode discussed in \autoref{sec:expansion_point}, which is avoided by construction if we choose to expand about the conditional maximum.

The residual error of the conditional maximum at large $\th$ has a different origin. At $\th=\pi/2$, the region $x<-1/32$ where the slice is bimodal carries $75\%$ of the exact marginalized likelihood. $\hat y(x)$ then lies on one of the two peaks, and the Gaussian that \autoref{eq:analytic_marg} integrates describes only that peak, so the analytically marginalized likelihood underestimates $L(x)$ there by roughly a factor of two. Where the two peaks merge, $\Ld_{yy}$ at $\hat y(x)$ approaches zero and the log-determinant term produces a narrow spike in $L_{\rm ana}(x)$. No single second-order expansion can describe a bimodal slice, so this residual error is a limitation of \autoref{eq:analytic_marg} itself rather than of the choice of expansion point.

\subsection{Non-quadratic nuisance parameters in 3D likelihoods}
\label{sec:3d_nonquadratic}

We next conduct our analysis on a log-likelihood surface that lives in 3 dimensions, $\Ld\pa{x,y,z}$.  We adopt the functional form
\begin{equation}
\label{eq:3d_like}
    \Ld\pa{x,y,z}=x'^2+y'^2+z^2+\pa{\a x'^2+\b y'}^2, 
\end{equation}
where
\begin{equation}
    \begin{aligned}
    \a, \b &\in \Re \\
      x'\pa{x,y} &= x\cos\theta+y\sin\theta \\
      y'\pa{x,y} &= -x\sin\theta+y\cos\theta.
    \end{aligned}
    \label{eq:3D_theta}
\end{equation}
Similar to the 2D case, the coefficients $\a$ and $\b$ introduce distortions to the otherwise Gaussian distribution via coupling of the $x'$ and $y'$ parameters; and the coordinate transformation allows us to rotate the likelihood surface in the $xy$-plane, and hence create correlations between $x$ and $y$. We evaluate the marginalized likelihood both numerically and analytically over $y$, over $z$, or over both $y$ and $z$. The four sets of coefficients used are the same as before: 
\begin{enumerate}
    \item \textbf{Uncorrelated Gaussian distribution:} $\a=0,\,\b=4,\,\th=0$. $x$, $y$ and $z$ are all quadratic parameters;
    \item \textbf{Correlated Gaussian distribution:} $\a=0,\,\b=4,\,\th=0.7$. $x$, $y$ and $z$ are all quadratic parameters;
    \item \textbf{Smiley face distribution:} $\a=-4,\,\b=4,\,\th=0$. $y$ and $z$ are quadratic parameters;
    \item \textbf{Tilted smiley face distribution:} $\a=-4,\,\b=4,\,\th=0.7$. Only $z$ is a quadratic parameter.
\end{enumerate}

\begin{figure}[t]
    \centering
    \includegraphics[width=\linewidth]{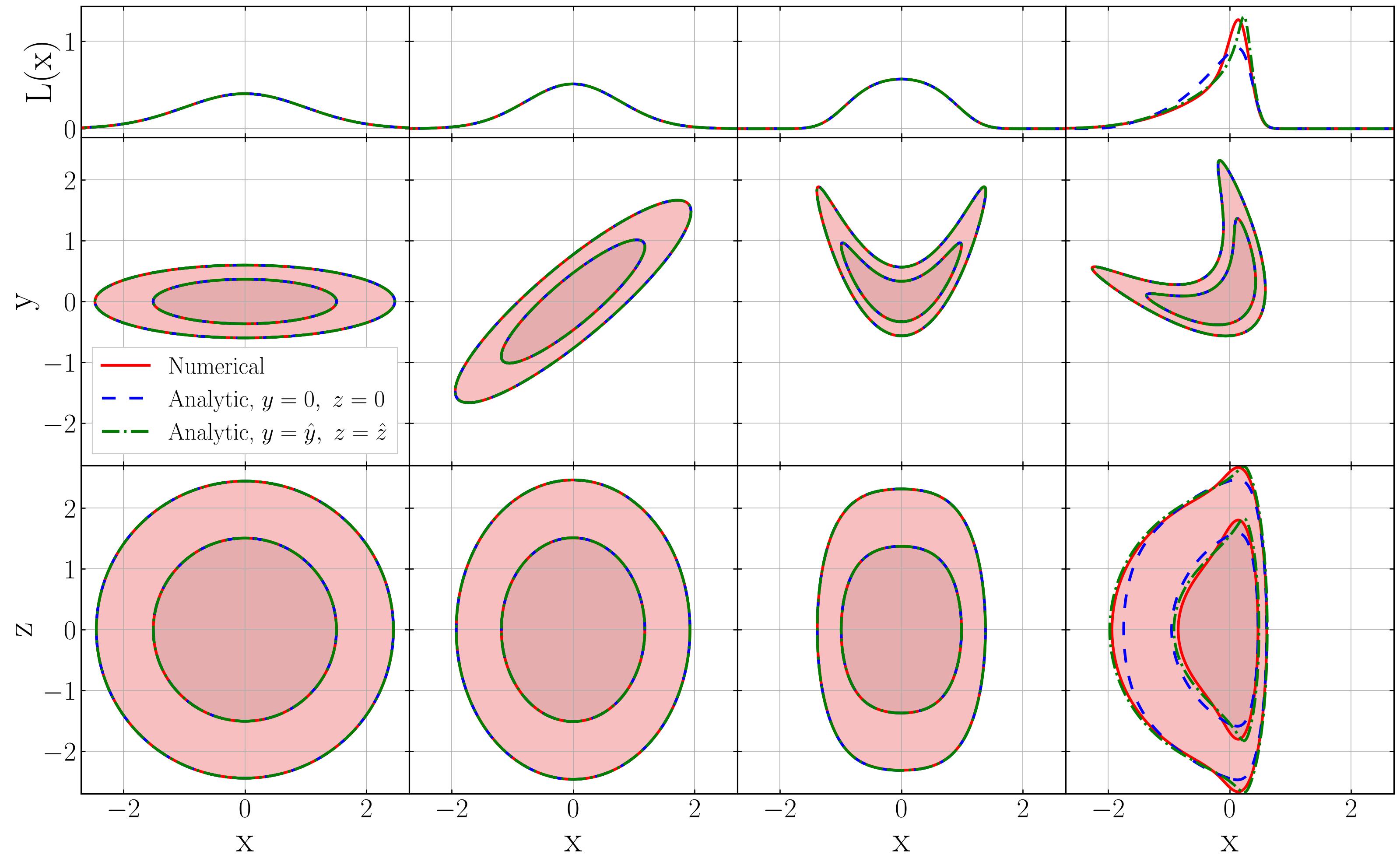}
    \caption{Results of numerical and analytic marginalization for the four sets of coefficients of \autoref{eq:3d_like}, ordered as in \autoref{fig:2d_catalog_marg_y}: from left to right, the uncorrelated Gaussian, the correlated Gaussian, the smiley face and the tilted smiley face. \textbf{Top row:} marginalized likelihood $L(x)$. \textbf{Middle row:} marginalized likelihood $L(x,y)$, obtained by marginalizing over $z$. \textbf{Bottom row:} marginalized likelihood $L(x,z)$, obtained by marginalizing over $y$. The contours enclose 68\% and 95\% of the marginalized likelihood. Numerical marginalization is plotted in red, analytic marginalization expanded about the fiducial values $y_{\rm fid}=0$ and $z_{\rm fid}=0$ in blue dashed lines, and analytic marginalization expanded about the conditional maximum ($\hat y$ when marginalizing over $y$, $\hat z$ when marginalizing over $z$) in green dash-dotted lines. Note here that the analytic $L(x)$ was obtained by performing analytic marginalization on $y$ and $z$ simultaneously (i.e. computing the 2$\times$2 Hessian for $\Ld_{\a\b}$), expanded about $(0,0)$ or about the joint conditional maximum $\pa{\hat y,\hat z}(x)$; performing 1D analytic marginalization consecutively generates the same results. Since $z$ is a quadratic parameter for all four distributions, the analytic $L(x,y)$ is exact for both choices of expansion point; the two choices differ only for the tilted smiley face, where $y$ is a non-quadratic parameter.}
    \label{fig:3d_catalog_marg}
\end{figure}

We initialize $L(x,y,z)$ on a $300\times300\times300$ grid, and with each distribution we compute the marginalized likelihoods $L(x,y), L(x,z), $ as well as $L(x)$ via both numerical and analytic marginalization. As in \autoref{sec:2d_nonquadratic}, we compare the two choices of expansion point for the analytic marginalization: the fiducial values $y_{\rm fid}=0$ and $z_{\rm fid}=0$, and the conditional maximum, which is $\hat y(x,z)$ when marginalizing over $y$, $\hat z(x,y)$ when marginalizing over $z$, and the joint conditional maximum $\pa{\hat y,\hat z}(x)$ when marginalizing over $y$ and $z$ simultaneously. Note that $z$ enters \autoref{eq:3d_like} only through $z^2$ and is not coupled to $x$ or $y$, so $\hat z=0$ identically and the two choices of expansion point coincide for $z$; any difference between marginalized likelihood arises from the marginalization over $y$. The results are depicted in \autoref{fig:3d_catalog_marg}.

The results presented in \autoref{fig:3d_catalog_marg} are consistent with our expectation and with the 2D case: when marginalizing over any quadratic parameters, analytic marginalization yields the exact marginalized likelihood for either choice of expansion point. This is the case for $L(x,y)$ in all four distributions, since $z$ is always a quadratic parameter, and for $L(x,z)$ and $L(x)$ in the Gaussian and smiley-face distributions. When marginalizing over non-quadratic parameters, such as $y$ in the case of tilted smiley face distribution, analytic marginalization produces a reasonable prediction for the exact marginalized likelihood, and the accuracy again depends on the expansion point. Because $z$ is uncoupled, the marginalized likelihood $L(x)$ is identical to that of the 2D tilted smiley face in \autoref{fig:2d_catalog_marg_y}: expanding about the conditional maximum recovers the sharp peak of $L(x)$, while expanding about $y_{\rm fid}=z_{\rm fid}=0$ underestimates it. The same behavior is seen in $L(x,z)$, where the 68\% contour obtained by expanding about $y_{\rm fid}=0$ is visibly displaced from the exact contour, while the contour obtained by expanding about $\hat y(x,z)$ follows it more closely. The extent of the deviation depends on the power of the said parameter. We present in Appendix \ref{sec:appendix_c} a comparison of the results of marginalizing through integration and analytic method as well as a discussion of error that arises when analytically marginalizing over a non-Gaussian parameter.

\subsection{Heavy-tailed likelihoods}
\label{sec:heavy_tails}

The likelihoods considered so far fall off exponentially away from their peak, since the log-likelihood grows at least quadratically in every direction. Likelihoods encountered in practice can have much heavier tails, for instance a Student-$t$ likelihood arises when the data covariance is itself estimated from a finite number of simulations~\cite{Sellentin_2016}.
We therefore construct heavy-tailed versions of the 2D likelihoods of \autoref{sec:2d_nonquadratic} to analyze. Denoting the log-likelihood of \autoref{eq:2d_like} by $\Ld_{\rm G}(x,y)$, we adopt the functional form
\begin{equation}
\label{eq:fat_like}
    \Ld_t\pa{x,y}=\pa{\nu+2}\ln\sb{1+\fr{\Ld_{\rm G}\pa{x,y}}{\nu}},
\end{equation}
where $\nu>0$ sets the heaviness of the tails: the likelihood $L_t\propto\sb{1+\Ld_{\rm G}/\nu}^{-(\nu+2)/2}$ falls off as a power of $\Ld_{\rm G}$ rather than exponentially, and in the limit $\nu\to\infty$, $\Ld_t\to\Ld_{\rm G}$ and we recover the distributions of \autoref{sec:2d_nonquadratic}. For $\a=0$, $\Ld_{\rm G}=x'^2+\pa{1+\b^2}y'^2$, so \autoref{eq:fat_like} is exactly the bivariate Student-$t$ distribution with $\nu$ degrees of freedom whose inverse scale matrix is $\mathrm{diag}\pa{1,1+\b^2}$ rotated by $\th$. Note that for finite $\nu$, $\Ld_t$ grows only logarithmically in $y$, so $y$ is not a quadratic parameter of $\Ld_t$ even when it is a quadratic parameter of $\Ld_{\rm G}$.

\begin{figure}[t]
    \centering
    \includegraphics[width=\linewidth]{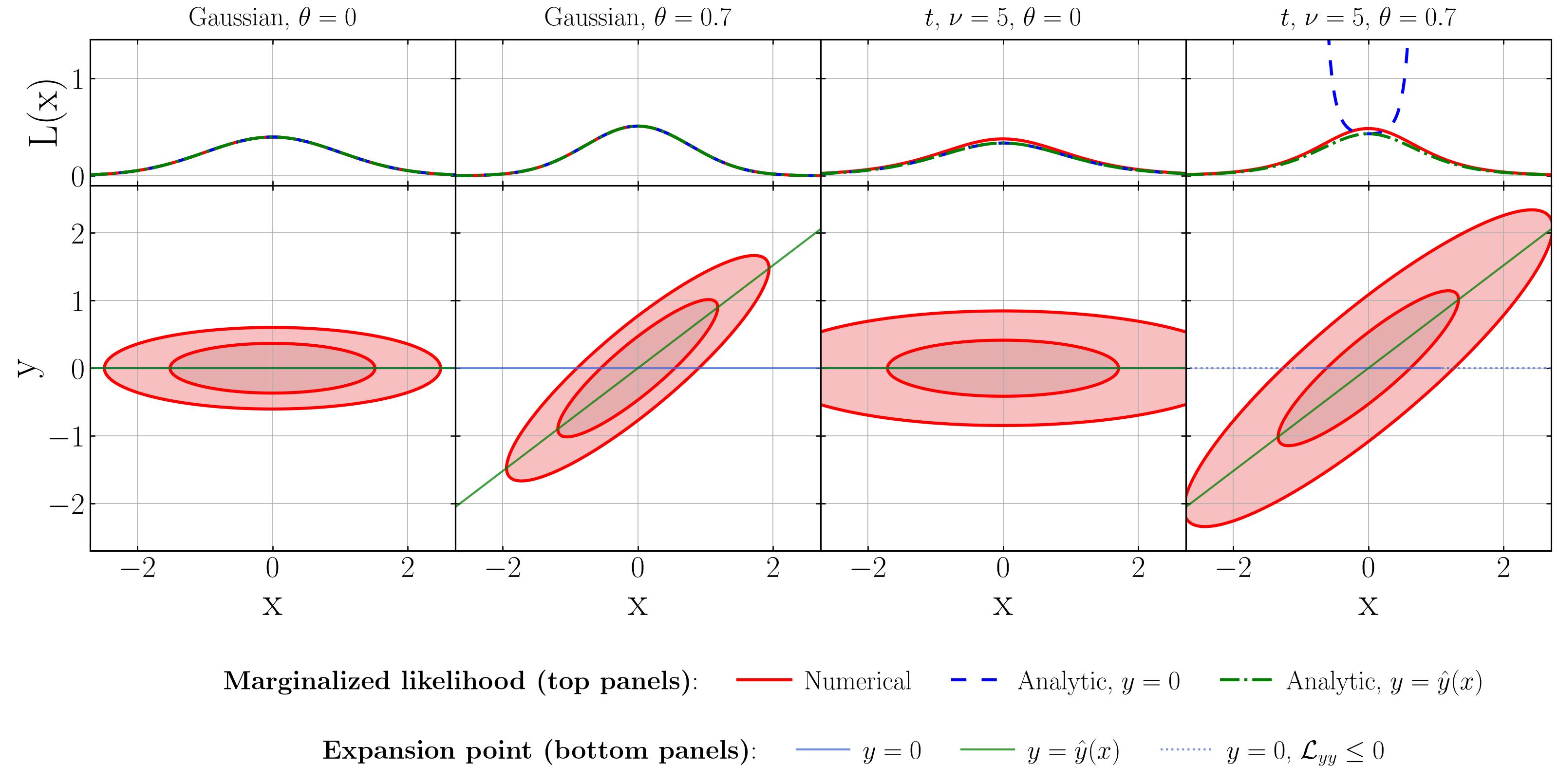}
    \caption{Results of numerical and analytic marginalization over $y$ for the heavy-tailed likelihood of \autoref{eq:fat_like} with $\a=0$ and $\b=4$. From left to right: the Gaussian distribution ($\nu\to\infty$) with $\th=0$ and $\th=0.7$, and the Student-$t$ distribution with $\nu=5$ with $\th=0$ and $\th=0.7$. \textbf{Top row:} marginalized likelihood $L(x)$; numerical marginalization is plotted in red, analytic marginalization expanded about the fiducial value $y_{\rm fid}=0$ in blue dashed lines, and analytic marginalization expanded about the conditional maximum $\hat y(x)$ in green dash-dotted lines. Both analytic results are divided by the normalization of the exact marginalized likelihood rather than normalized to unity. \textbf{Bottom row:} full likelihood distributions $L(x,y)$ with their 68\% and 95\% contours, together with the two expansion points: $y=0$ (thin blue line, dotted where $\Ld_{yy}(x,0)\leq0$) and $\hat y(x)$ (thin green line).}
    \label{fig:heavy_tail_catalog}
\end{figure}

We focus on $\a=0$ and $\b=4$, and compare the Gaussian distribution ($\nu\to\infty$) with the Student-$t$ distribution with $\nu=5$, each without rotation ($\th=0$) and with rotation ($\th=0.7$). To capture the power-law tails, we sample $1201\times1201$ equally spaced points over $[-12,12]^2$, with the same spacing as before, and marginalize over $y$ both numerically and analytically, expanding about either the fiducial value $y_{\rm fid}=0$ or the conditional maximum $\hat y(x)$. Because the expansion about $y_{\rm fid}$ can diverge where $\Ld_{yy}\to0^+$, we do not normalize the analytically marginalized likelihood to unity. Instead, we restore the constant dropped in \autoref{eq:analytic_marg} and divide $L_{\rm ana}(x)$ by the normalization of the exact marginalized likelihood, so that the comparison also tests the overall amplitude of $L_{\rm ana}(x)$. The results are shown in \autoref{fig:heavy_tail_catalog}.

For the Gaussian distributions, $y$ is a quadratic parameter and all three curves coincide. For the untilted Student-$t$ distribution, $\hat y(x)=0$, so the two choices of expansion point coincide, and both reproduce the shape of the exact marginalized likelihood. As shown in \autoref{sec:appendix_studentt}, the gradient term of \autoref{eq:analytic_marg} vanishes and the log-determinant term supplies exactly the $-\ln\pa{1+w}$ needed to lower the prefactor of the logarithm from $\nu+2$ to $\nu+1$ (\autoref{eq:studentt_ana_rho0}). The analytically marginalized likelihood lies below the exact one by a constant factor, $e^{-\Delta C/2}\approx0.89$ for $\nu=5$, which is the error of the Laplace approximation to the $y$-integral (\autoref{eq:studentt_offset}) and does not affect the shape of the normalized marginal.

The two choices of expansion point produce drastically different marginalized likelihoods for the tilted Student-$t$ distribution. Expanding about the conditional maximum, analytic marginalization still reproduces the shape of $L(x)$, with the same constant offset as in the untilted case, for any correlation between $x$ and $y$ and any $\nu>0$ (\autoref{eq:studentt_ana_yhat}). Expanding about the fiducial value fails: the peak of the marginalized likelihood at $x=0$ becomes a local minimum (\autoref{eq:studentt_curvature}), and the analytically marginalized likelihood diverges as $|x|$ approaches $x_{\rm crit}\approx1.07$, beyond which the curvature $\Ld_{yy}(x,0)$ is negative and \autoref{eq:analytic_marg} is undefined (\autoref{eq:studentt_xcrit}). This is the overshoot of \autoref{sec:expansion_point} in its extreme form. Because $\Ld_t$ grows only logarithmically, the likelihood slice flattens away from its peak and eventually becomes concave in $y$. As $|x|$ increases, the peak of the slice, $\hat y(x)$, moves away from $y_{\rm fid}=0$, which is left in this flat region: the Gaussian predicted from it is first too wide and too tall (bottom row of \autoref{fig:schematic_expansion_point}), and then cannot be predicted at all. In the Gaussian limit, the curvature is the same everywhere along the slice, and both expansion points predict the same Gaussian (top row of \autoref{fig:schematic_expansion_point}).

\begin{figure}[t]
    \centering
    \includegraphics[width=\linewidth]{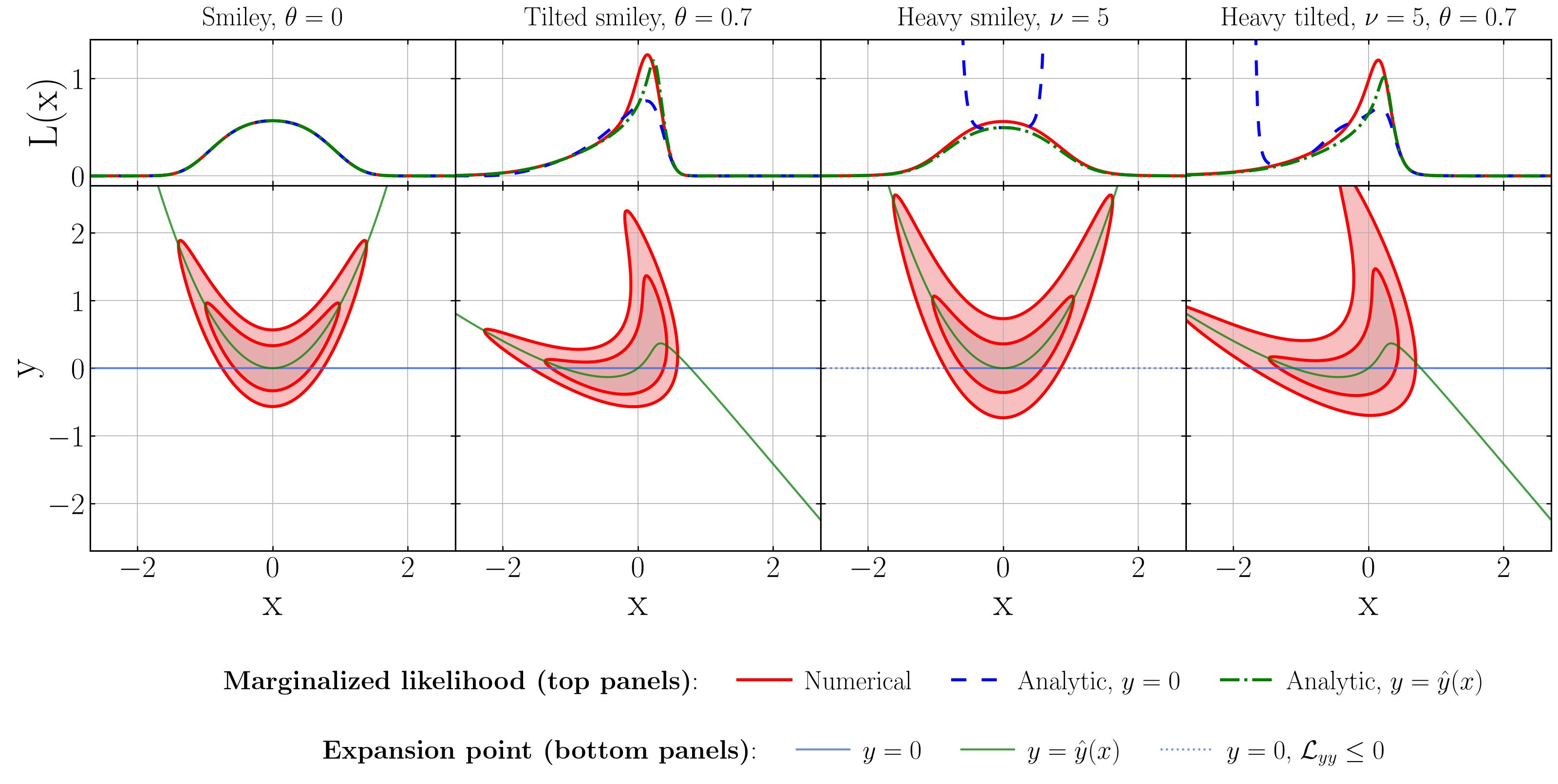}
    \caption{Same as \autoref{fig:heavy_tail_catalog}, for the smiley-face distributions, $\a=-4$ and $\b=4$. From left to right: the smiley face ($\th=0$) and the tilted smiley face ($\th=0.7$) of \autoref{sec:2d_nonquadratic} ($\nu\to\infty$), and their heavy-tailed counterparts with $\nu=5$. \textbf{Top row:} marginalized likelihood $L(x)$; numerical marginalization is plotted in red, analytic marginalization expanded about $y_{\rm fid}=0$ in blue dashed lines, and analytic marginalization expanded about $\hat y(x)$ in green dash-dotted lines, with both analytic results divided by the normalization of the exact marginalized likelihood. \textbf{Bottom row:} full likelihood distributions $L(x,y)$ with their 68\% and 95\% contours, together with the two expansion points: $y=0$ (thin blue line, dotted where $\Ld_{yy}(x,0)\leq0$) and $\hat y(x)$ (thin green line).}
    \label{fig:heavy_tail_smiley}
\end{figure}

The same pattern holds for the heavy-tailed smiley-face-shaped likelihoods, shown in \autoref{fig:heavy_tail_smiley}, where we compare the smiley and tilted smiley faces of \autoref{sec:2d_nonquadratic} ($\a=-4$, $\b=4$, $\nu\to\infty$) with their heavy-tailed counterparts ($\nu=5$). In the Gaussian limit, the results reproduce those of \autoref{fig:2d_catalog_marg_y}: analytic marginalization is exact for the smiley face, where $y$ is a quadratic parameter, while for the tilted smiley face the expansion about $\hat y(x)$ recovers the sharp peak of $L(x)$ and the expansion about $y_{\rm fid}=0$ underestimates it.

For the heavy-tailed smiley face, $y$ is still a quadratic parameter of $\Ld_{\rm G}$, so that $\Ld_{\rm G}=A(x)+B(x)\sb{y-\hat y(x)}^2$, and the argument of \autoref{sec:appendix_studentt} carries over: both the exact marginalization and the analytic marginalization about $\hat y(x)$ give
\begin{equation}
\label{eq:fat_quadratic_y}
    \Ld(x)=\pa{\nu+1}\ln\sb{1+\fr{A(x)}{\nu}}+\ln B(x)+\text{const.}
\end{equation}
The expansion about the conditional maximum therefore reproduces the exact shape of $L(x)$, and lies below it by the same constant factor $e^{-\Delta C/2}\approx0.89$ as for the Student-$t$ distribution. Expanding about $y_{\rm fid}=0$, which no longer coincides with $\hat y(x)$ for $\a\neq0$, fails in the same way as for the tilted Student-$t$ distribution: $\Ld_{yy}(x,0)$ changes sign at $|x|=0.78$, beyond which the analytic marginalization is undefined over a region carrying $24\%$ of the exact marginalized likelihood, and the analytically marginalized likelihood diverges as $|x|$ approaches this point. This breakdown occurs without any rotation and even though $y$ is a quadratic parameter of $\Ld_{\rm G}$: as $|x|$ grows, $\hat y(x)$ moves away from $y=0$ along the arms of the smiley face, until $y_{\rm fid}=0$ falls in the tail of the slice where $\Ld_t$ is concave in $y$.

For the heavy-tailed tilted smiley face, $y$ is no longer a quadratic parameter of $\Ld_{\rm G}$, and the expansion about $\hat y(x)$ is no longer exact: as in the Gaussian limit, it underestimates the height of the peak of $L(x)$, here by more because of the additional Laplace offset. Once both distributions are normalized, however, its accuracy is essentially that of the Gaussian tilted smiley face: the mean is shifted by $0.001\s$ (compared to $0.02\s$ for $\nu\to\infty$), $\Delta\s/\s_{\rm num}=0.04$, and $H=0.05$ in both cases. The expansion about $y_{\rm fid}=0$ is again undefined, for $x<-1.84$ in this case, over a region carrying $3\%$ of the exact marginalized likelihood, and diverges as $x$ approaches this point from above. Heavy tails therefore do not by themselves degrade analytic marginalization about the conditional maximum; its accuracy is set by how far $y$ departs from being a quadratic parameter of $\Ld_{\rm G}$. Expanding about a fiducial value, on the other hand, can leave \autoref{eq:analytic_marg} undefined even when $y$ is a quadratic parameter of $\Ld_{\rm G}$.

\subsection{Summary of the synthetic case studies}
\label{sec:synthetic_summary}

The results of this section can be summarized as follows.
\begin{itemize}
    \item \textbf{Quadratic nuisance parameters.} Analytic marginalization is exact for either choice of expansion point around which to take derivatives in \autoref{eq:analytic_marg}, even when the parameter is coupled to non-quadratic ones and the marginalized likelihood is far from Gaussian (\autoref{fig:2d_catalog_marg_y} and \autoref{fig:3d_catalog_marg}).
    \item \textbf{Non-quadratic nuisance parameters.} The accuracy depends on the expansion point for the derivatives. Expanding about the conditional maximum stays accurate over the full range of rotation angles, with $|\Delta\mu/\s_{\rm num}|\leq0.4$, $|\Delta\s/\s_{\rm num}|\leq0.14$ and $H\leq0.23$. Expanding about the fiducial value degrades faster and becomes undefined for $\th\gtrsim1.15$ (\autoref{fig:y_choice_comp}).
    \item \textbf{Heavy tails.} Expanding about the conditional maximum reproduces the exact shape of $L(x)$ whenever $y$ is a quadratic parameter of the underlying $\Ld_{\rm G}$, up to a constant normalization offset. Expanding about the fiducial value can leave \autoref{eq:analytic_marg} undefined over part of the parameter space, even in that case (\autoref{fig:heavy_tail_catalog} and \autoref{fig:heavy_tail_smiley}).
    \item \textbf{Remaining limitation.} When the likelihood slice at fixed $\theta$ is bimodal, no single second-order expansion can describe it, and analytic marginalization is inaccurate for either choice of expansion point. This is the case for the smiley face rotated by $\th=\pi/2$, where the analytic result underestimates $L(x)$ by about a factor of two over the bimodal region (\autoref{sec:2d_nonquadratic} and \autoref{fig:y_choice_comp}).
\end{itemize}
Expanding about the conditional maximum is therefore the more robust choice for non-quadratic nuisance parameters. Its additional cost is discussed in \autoref{sec:cost_condmax}.

\section{Cosmological application: baryon acoustic oscillations analysis}
\label{sec:bao_case_study}

We now present an explicit example, applying our analytic-marginalization methodology to a realistic cosmological likelihood and comparing to standard marginalization that uses MCMC. Our goal is to use a likelihood from a current cosmological analysis that requires a nontrivial marginalization over a number of nuisance parameters. With that in mind, we choose 
baryon acoustic oscillations (BAO). 

Specifically, we consider the extraction of the BAO peak location from the measurements of the galaxy clustering power spectrum. For a given sample of tracers, there are actually two BAO peak-location parameters, $\alpha_\perp$ and $\alpha_\parallel$, defined  for galaxy pairs oriented respectively in the perpendicular and parallel direction to the line-of-sight. These two parameters are formally defined as
\begin{equation}
\alpha_\perp\equiv \frac{D_{A}(z)}{r_d}  \frac{r_{d,\text{fid}}}{D_{A,\text{fid}}(z)}, \\\quad
\alpha_\parallel\equiv \frac{H_\text{fid}(z) r_{d,\text{fid}}}{H(z) r_d}.
\end{equation}

Here the fiducial cosmology ("fid") is used to convert the measured redshift to the distance and establish the conversion factors between the fitting template and true values of $r_d$. The values of $\alpha_{\parallel}$ and $\alpha_{\perp}$ in the fiducial cosmology are unity. 

The procedure is to first fit a template to the power spectrum. The template assumes some fixed fiducial cosmological model and has a key feature of allowing freedom in the horizontal shift of the BAO features in k-space.  Specifically (and still assuming the isotropic BAO case for the moment), the BAO shift is controlled by the $\alpha$, defined as
\begin{equation}
\alpha \equiv \frac{D_{V}(z)}{r_d} \cdot \frac{r_{d,\text{fid}}}{D_{V,\text{fid}}(z)}.
\label{eq:ashif}
\end{equation}
Here we have defined a generalized distance $D_V(z) \equiv [cz(1+z)^2 D_A(z)^2 H^{-1}(z)]^{1/3}$, where $D_A(z)$ is the angular diameter distance, $H(z)$ is the Hubble parameter, and $r_d$ is the comoving sound horizon at the drag epoch. The subscript $``\text{fid}"$ refers to the corresponding values at the (fixed) fiducial cosmology which is used to renormalize the alphas to dimensionless numbers near unity, while $D_V$, $H(z)$, and $r_d$ are evaluated in the cosmological model that is being tested. The values of $\alpha_{\parallel}$ and $\alpha_{\perp}$ in the fiducial cosmology are unity.

We study the process of extracting the two alphas from the measurements of the galaxy power spectrum. Following the notation of Ref.~\cite{Pan2024}, we adopt the power spectrum model and survey specifications from Ref.~\cite{Pan2024}, to which we refer the reader for full details of the template construction, covariance modeling, and survey assumptions. For convenience, here we summarize the key ingredients relevant for analytic marginalization. We use the monopole and quadrupole moments of the anisotropic galaxy power spectrum as the observables, with template multipoles
\begin{align}
P_0(k) &= \frac{1}{2\,\alpha_\perp^2 \alpha_\parallel}
\int_{-1}^{1} d\mu \, P(k_{\rm aniso},\mu_{\rm aniso}) + A_0(k), \\
P_2(k) &= \frac{5}{2\,\alpha_\perp^2 \alpha_\parallel}
\int_{-1}^{1} d\mu \, P(k_{\rm aniso},\mu_{\rm aniso})\,\mathcal{L}_2(\mu) + A_2(k),
\end{align}
where $P(k_{\rm aniso},\mu_{\rm aniso})$ is the anisotropic power spectrum template, $\mathcal{L}_2$ is the second Legendre polynomial, and $A_0(k)$ and $A_2(k)$ are broadband polynomial terms

\begin{equation}
  A_\ell(k) = \begin{cases} 
    a_{\ell,1}k^{-3}+a_{\ell,2}k^{-2}+a_{\ell,3}k^{-1}+a_{\ell,4}+a_{\ell,5}k & \text{Pre-reconstruction,}\\ 
    a_{\ell,1}k^{-3}+a_{\ell,2}k^{-2}+a_{\ell,3}k^{-1}+a_{\ell,4}+a_{\ell,5}k^2 & \text{Post-reconstruction.}
  \end{cases}
\end{equation}

The template includes an overall amplitude parameter $B$, redshift-space distortions ($\beta$), Fingers-of-God suppression ($\Sigma_{\rm FoG}$), and BAO damping ($\Sigma_\perp$ and $\Sigma_\parallel$). The BAO peak-location parameters $\alpha_\perp$ and $\alpha_\parallel$ enter through the anisotropic rescaling variables $(k_{\rm aniso},\mu_{\rm aniso})$; explicit expressions and the full model definition are given in Ref.~\cite{Pan2024}. For simplicity, we work with a noiseless data vector, and the covariance matrix is constructed from the DESI, DESI~II, and MegaMapper survey specifications adopted in Ref.~\cite{Pan2024}.

Ref.~\cite{Pan2024}, samples the full 17-parameter posterior, consisting of $\alpha_\perp$, $\alpha_\parallel$, and 15 nuisance parameters, using MCMC. In the present work, by contrast, we fix $B$, $\beta$, and $\Sigma_{\perp,\parallel}$ to their fiducial values, and analytically marginalize over the ten polynomial nuisance coefficients $a_{\ell,i}$ together with $\Sigma_{\rm FoG}$. While the $a_{\ell,i}$ enter the model linearly, $\Sigma_{\rm FoG}$ is a non-linear parameter: it enters through the Fingers-of-God suppression of the template represented by a term that has this quantity in an exponent (see Eq.~(3.11) in ref.~\cite{Pan2024}), and is therefore non-quadratic in the sense of \autoref{sec:expansion_point}. This reduces the problem from a 13-dimensional likelihood to a 2-dimensional likelihood in the $(\alpha_\perp,\alpha_\parallel)$ plane, which we evaluate on a grid.

\begin{figure}[h!]
    \centering
    \includegraphics[width=0.75\linewidth]{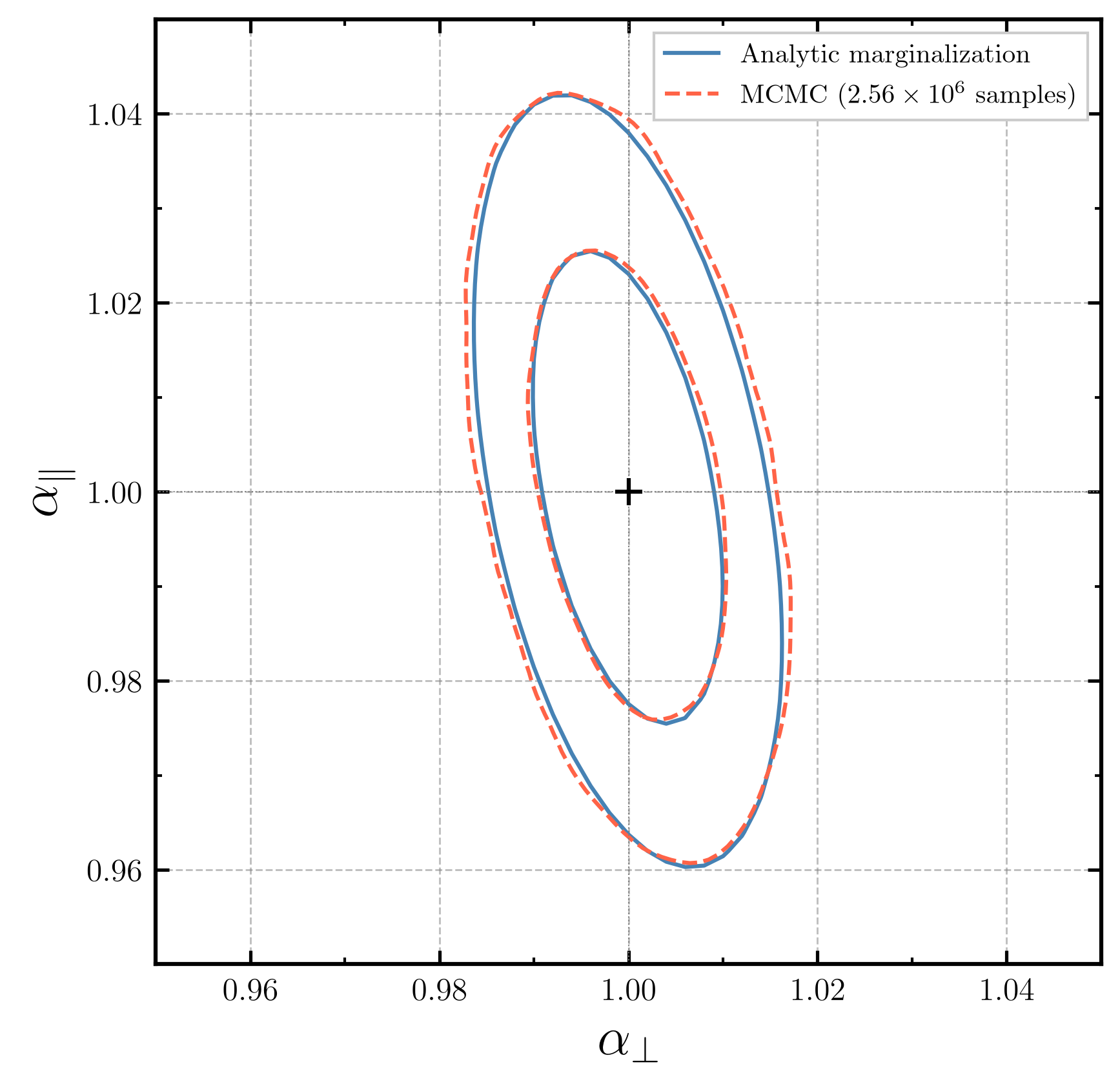}
    \caption{Comparison of the results of analytically marginalizing over $a_{\ell,i}$ and the non-linear parameter $\Sigma_{\rm FoG}$ in the Ref.~\cite{Pan2024} BAO likelihood with the constraints obtained from MCMC. The resulting contours in $(\a_\perp, \a_\parallel)$ are in good agreement. Using 128 walkers each performing 20000 samples, MCMC takes about 7.9 hours to complete, while the analytic marginalization method takes about 75 seconds to complete.}
    \label{fig:bao_mcmc_vs_analytic_fog}
\end{figure}

The MCMC run imposes flat priors $0.8\leq\a_\perp,\a_\parallel\leq1.2$, $-5000\leq a_{\ell,i}\leq5000$ on all ten broadband coefficients, and $0\leq\Sigma_{\rm FoG}\leq40$, while analytic marginalization integrates each nuisance parameter over the real line (\autoref{sec:priors}). The bounds are wide compared to the posterior width of every sampled parameter; the broadest, $a_{2,5}$, has a posterior standard deviation of $\approx450$. With narrower bounds of $\pm1000$ the chain truncates the distribution of $a_{2,5}$, which slightly narrows the MCMC constraint. Because $\Sigma_{\rm FoG}$ enters non-linearly in the model, $\Ld_{\a\b}$ is no longer independent of $(\a_\perp,\a_\parallel)$ and of the data; it is recomputed at every grid point, and the log-determinant term of \autoref{eq:analytic_marg} is no longer a constant. We expand about the conditional maximum of the nuisance parameters (\autoref{sec:expansion_point}), located by Newton iteration at each grid point.
We generate a grid of 51$\cross$51 data points in the $\alpha_\perp$ and $\alpha_\parallel$ space and use automatic differentiation (\textit{autodiff}) in JAX (\autoref{sec:autodiff}) to find the gradient and Hessian associated with each nuisance parameter. After reassembling the information using the methodology described in \autoref{eq:analytic_marg}, we obtain the likelihood contour in \autoref{fig:bao_mcmc_vs_analytic_fog} which we compare to that obtained through MCMC. The likelihoods are in good agreement even though $\Sigma_{\rm FoG}$ is non-linear, with the standard deviations of $\a_\perp$ and $\a_\parallel$ agreeing to better than $1\%$. The MCMC run uses 128 walkers performing 20000 samples each, after 2000 burn-in steps, and takes about 7.9 hours in total on a local machine, while analytic marginalization with the help of autodiff took about 75 seconds. This demonstrates that analytic marginalization has the potential to drastically decrease the amount of computational resources needed when marginalizing over a large number of nuisance parameters; we account for this speedup in terms of likelihood evaluations in \autoref{sec:cost}. When only the ten linear $a_{\ell,i}$ are marginalized, $\Ld_{\a\b}$ is computed once and the analytic result is exact.

\section{Computational cost}
\label{sec:cost}

Having established when analytic marginalization is accurate, and applied it to the BAO likelihood of \autoref{sec:bao_case_study}, we now turn to its computational cost, which we measure by the number of likelihood evaluations required to obtain the marginalized likelihood. In \autoref{sec:autodiff} we compare analytic and numerical marginalization for a fixed expansion point, and in \autoref{sec:cost_condmax} we discuss the additional cost of locating the conditional maximum.

\subsection{Analytic versus numerical marginalization}
\label{sec:autodiff}

For a fixed expansion point, \autoref{eq:analytic_marg} requires $\Ld_0$, $\Ld_\a$ and $\Ld_{\a\b}$ at each point of the retained parameter subspace. We compute them by \emph{automatic differentiation} with JAX \cite{jax2018github}: rather than approximating a derivative by finite differences, automatic differentiation applies the chain rule to the program that evaluates the likelihood, returning derivatives that are exact to machine precision \cite{Griewank2008,Baydin2018}. We write $\kappa$ for the cost of obtaining all three quantities, $\Ld_0$, $\Ld_\a$ and $\Ld_{\a\b}$, at one point, in units of one likelihood evaluation. In reverse mode, the value and gradient together cost a small, fixed number of likelihood evaluations, independent of the number of nuisance parameters $N$, and the Hessian costs about $N$ times as much \cite{Griewank2008}, so that $\kappa$ grows only linearly with $N$. Finite differences, by contrast, would require $\sim2N^2$ evaluations for the Hessian.

Marginalizing from $\Re^{M+N}$ to $\Re^M$ on a grid of $n_{\rm grid}$ points per dimension then requires
\begin{equation}
\label{eq:nea}
    n_{\rm ana}=\kappa\,(n_{\rm grid})^M
\end{equation}
likelihood evaluations analytically, compared to $n_{\rm num}=(n_{\rm grid})^{M+N}$ for numerical integration on the same grid. Analytic marginalization therefore reduces the number of likelihood evaluations by
\begin{equation}
\label{eq:savings}
    \frac{n_{\rm num}}{n_{\rm ana}}=\frac{(n_{\rm grid})^N}{\kappa},
\end{equation}
a factor that grows exponentially with the number of nuisance parameters.

\begin{figure}[t]
    \centering
    \includegraphics[width=0.9\linewidth]{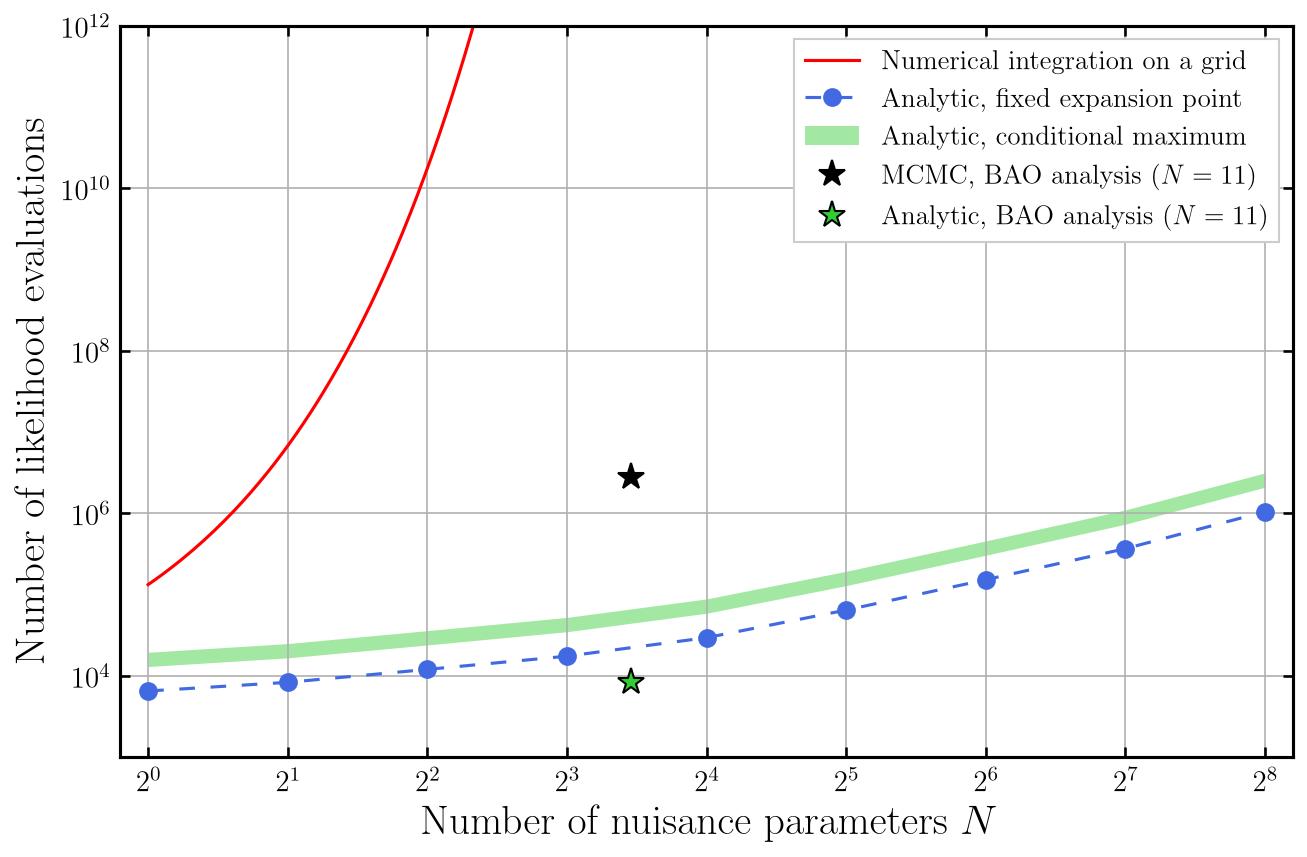}
    \caption{Number of likelihood evaluations required to obtain the marginalized likelihood on a $51\times51$ grid in two retained parameters, as a function of the number of nuisance parameters $N$. \textbf{Red:} numerical integration on a grid with the same number of points per dimension. \textbf{Blue dashed:} analytic marginalization about a fixed expansion point, \autoref{eq:nea}, with $\kappa$ measured with JAX on a mock likelihood in which the nuisance parameters enter nonlinearly. \textbf{Green band:} analytic marginalization about the conditional maximum, which costs $2-3$ times as much (\autoref{sec:cost_condmax}). \textbf{Black star:} the MCMC chain of the BAO analysis of \autoref{sec:bao_case_study}, with $N=11$. \textbf{Green star:} the measured cost of analytic marginalization about the conditional maximum in the same analysis; it lies below the curves for the mock likelihood because ten of the eleven nuisance parameters enter linearly and the evaluation of the template is shared by all iterations at a grid point (\autoref{sec:cost_condmax}).}
    \label{fig:cost_comparison}
\end{figure}

\autoref{fig:cost_comparison} shows this comparison for $M=2$ and $n_{\rm grid}=51$, as in \autoref{sec:bao_case_study}. We measure $\kappa$ as the wall-clock time of the derivatives divided by that of one likelihood evaluation, on a mock likelihood with the structure of the BAO likelihood: a template shifted by a single dilation parameter, with $N$ nuisance parameters entering as multiplicative factors. We find $\kappa\lesssim N+2$ up to $N=64$, so that analytic marginalization requires $\sim10^4$ likelihood evaluations for $N\lesssim10$ and $\sim10^6$ for $N=256$. Numerical integration on the grid already requires $1.3\times10^5$ evaluations for $N=1$ and more than $10^{10}$ for $N=4$. For more than a few nuisance parameters the practical alternative is therefore MCMC; the chain of \autoref{sec:bao_case_study} used $2.82\times10^6$ likelihood evaluations, including burn-in, for $N=11$ (black star), well above the analytic count at the same $N$.

When the nuisance parameters enter the model linearly, the Hessian does not depend on the retained parameters and is computed only once, so the cost per grid point reduces to that of the value and gradient, $\kappa\approx2$. This is the case for the ten broadband coefficients of the BAO analysis, for which the $51\times51$ grid requires $\sim5\times10^3$ likelihood evaluations.

\subsection{Cost of locating the conditional maximum}
\label{sec:cost_condmax}

When expanding about the conditional maximum, $\hat\phi(\theta)$ must be located at each point of the retained parameter subspace before \autoref{eq:analytic_marg} can be evaluated there. We find it with Newton's method, which uses the same derivatives that \autoref{eq:analytic_marg} already requires: each iteration takes the step of \autoref{eq:newton_step} at a cost of $\kappa$ likelihood evaluations, plus one evaluation to check that the step lowers $\Ld$. We stop when the gradient term of \autoref{eq:analytic_marg}, $\Ld_\a\sb{\Ld^{\a\b}}^{-1}\Ld_\b$, falls below a tolerance, and the derivatives from the last iteration are the ones used in \autoref{eq:analytic_marg}. Writing $n_{\rm iter}$ for the number of derivative evaluations per grid point, the total number of likelihood evaluations becomes
\begin{equation}
\label{eq:nana_max}
    n_{\rm ana}^{\rm max} \simeq \sb{n_{\rm iter}\,\kappa + \pa{n_{\rm iter}-1}}(n_{\rm grid})^M \approx n_{\rm iter}\,n_{\rm ana} .
\end{equation}
Locating the conditional maximum therefore multiplies the cost by $n_{\rm iter}$, and does not change the scaling of \autoref{eq:savings}.

The value of $n_{\rm iter}$ depends on how close the search starts to $\hat\phi(\theta)$. Because $\hat\phi(\theta)$ varies smoothly with $\theta$, the search at each grid point can be started from the conditional maximum found at the neighbouring point. Doing so for the non-quadratic cases of \autoref{sec:implementation}, we find a mean $n_{\rm iter}$ between $2.0$ and $2.7$, and no grid point requires more than three derivative evaluations (green band in \autoref{fig:cost_comparison}). The exception is the smiley face rotated by $\th=\pi/2$: where the likelihood slice becomes bimodal, $\Ld_{yy}$ vanishes at $\hat y(x)$ and the search needs up to $99$ iterations at the two grid points closest to $x=-1/32$, a region where \autoref{eq:analytic_marg} is inaccurate regardless (\autoref{sec:2d_nonquadratic}). In the BAO analysis with $\Sigma_{\rm FoG}$ ($N=11$), where each search was instead started from the fiducial values and run to a tighter tolerance, the mean was $n_{\rm iter}=11.5$. There, however, a likelihood evaluation is dominated by the evaluation of the template at the given $(\a_\perp,\a_\parallel)$, which is shared by all iterations at a grid point, so that the search adds little: the full grid costs the equivalent of $8.4\times10^3$ likelihood evaluations, about $3$ per grid point (green star in \autoref{fig:cost_comparison}). This is a factor of $\approx340$ below the $2.82\times10^6$ evaluations of the MCMC chain, consistent with the reduction in wall-clock time from $7.9$ hours to $75$ seconds.

Finally, there is no additional cost when the nuisance parameters are quadratic. In that case the second-order expansion is exact, the Newton step of \autoref{eq:newton_step} lands on $\hat\phi(\theta)$ from any expansion point, and \autoref{eq:analytic_marg} evaluated at a fixed point already gives the exact marginalized likelihood, so no search is needed, as for the BAO broadband coefficients of \autoref{sec:bao_case_study}.

\section{Conclusion}
\label{sec:conclusion}

A typical data analysis in modern cosmology contains a number of nuisance parameters over which we have to marginalize in order to obtain posteriors on the parameters of interest. This marginalization is typically done numerically, by sampling the full parameter space and integrating the likelihood over the nuisance parameters weighted by appropriate priors. A massive speedup --- and, equally importantly, a simplification of the analysis workflow --- can be obtained if any of the nuisance parameters can be marginalized over analytically. Analytic marginalization is known to be exact when the log-likelihood is at most quadratic in the nuisance parameters, as is the case when they enter the model linearly. Many nuisance parameters do not satisfy this condition, and the question arises how accurate and feasible analytic marginalization is for general likelihoods.

In this paper, we studied analytic marginalization through the second-order expansion of the log-likelihood on a number of synthetic two- and three-dimensional likelihoods, including strongly non-Gaussian and heavy-tailed ones, and applied it to a realistic cosmological analysis. Our main findings are as follows. First, marginalization over quadratic parameters is exact for any choice of expansion point at which the derivatives are evaluated, even when these parameters are coupled to non-quadratic ones and the resulting marginalized likelihood is far from Gaussian (\autoref{fig:2d_catalog_marg_y} and \autoref{fig:3d_catalog_marg}). Second, for non-quadratic  nuisance parameters, the accuracy depends on where the log-likelihood is expanded. Expanding about the conditional maximum of the nuisance parameters remains accurate over the full range of non-Gaussianity we tested, with the mean of the marginalized likelihood shifted by at most $0.4\s$ and its width within $14\%$ of the exact value (\autoref{fig:y_choice_comp}). Expanding about a fixed fiducial value is less accurate, and can leave the analytic result undefined where the Hessian at the fiducial point is not positive definite; for heavy-tailed likelihoods this occurs even when the parameter is quadratic in the underlying Gaussian log-likelihood (\autoref{fig:heavy_tail_catalog} and \autoref{fig:heavy_tail_smiley}). Third, the one case that no choice of expansion point can fix is a conditional distribution that is bimodal in the nuisance parameters, which a single second-order expansion cannot describe; we encountered this for the smiley face rotated by $\th=\pi/2$, where the analytic result underestimates the marginalized likelihood by about a factor of two (\autoref{sec:2d_nonquadratic}).

We then applied analytic marginalization to the BAO likelihood of Ref.~\cite{Pan2024}, marginalizing over its ten broadband coefficients $a_{\ell,i}$ together with the Fingers-of-God parameter $\Sigma_{\rm FoG}$. The broadband coefficients enter the model linearly and are therefore quadratic parameters, while $\Sigma_{\rm FoG}$ enters non-linearly, so the Hessian depends on $(\alpha_\perp,\alpha_\parallel)$ and we expand about the conditional maximum of the nuisance parameters at each grid point. Using automatic differentiation in JAX, we obtained the marginalized likelihood in the $(\alpha_\perp,\alpha_\parallel)$ plane in about $75$ seconds, compared to about $7.9$ hours for an MCMC chain, with the standard deviations of $\alpha_\perp$ and $\alpha_\parallel$ agreeing to better than $1\%$ (\autoref{fig:bao_mcmc_vs_analytic_fog}). When only the broadband coefficients are marginalized, the analytic result is exact and the Hessian needs to be computed only once.

Finally, we quantified the cost of the method in terms of likelihood evaluations. With automatic differentiation, the value, gradient and Hessian of the log-likelihood at one point cost a number of likelihood evaluations that grows only linearly with the number of nuisance parameters $N$. Compared to numerical integration on a grid, analytic marginalization therefore reduces the number of likelihood evaluations by a factor that grows exponentially with $N$ (\autoref{eq:savings} and \autoref{fig:cost_comparison}). Locating the conditional maximum, which our synthetic results recommend for non-quadratic parameters, multiplies the cost by the number of Newton iterations, $2-3$ when each search is started from the neighbouring grid point, and is unnecessary for quadratic parameters. In our BAO example, the full analysis cost the equivalent of $8.4\times10^3$ likelihood evaluations, a factor of $\approx340$ fewer than the MCMC chain.

The data from upcoming ground and space missions, and the increase in precision in their measurements, are resulting in ever-more complex cosmological-parameter likelihood analyses, and especially in a growing number of nuisance parameters. It is therefore reasonable to expect that the importance of analytic marginalization will only grow in the years to come.

\bibliography{refs.bib}

\appendix

\section{Analytic Marginalization: Derivation from Taylor Expansion}
\label{sec:appendix_a}
In this section, we will present the derivation for the analytic marginalization algorithm in a pedagogical manner.

Let $L(D|\Phi, \Md)$ denote an arbitrary likelihood function that depends on some cosmological data set, $D$, given parameters $\Phi$ and model $\Md$. The set of parameters $\Phi$ consists of a set of $M$ cosmological parameters, $\theta\in\Re^M$, and $N$ nuisance parameters, $\phi\in\Re^N$. $\Phi=(\theta,\phi)\in\Re^{M+N}$. Let $\mathcal{L}$ denote the log-likelihood such that $\Ld=-2\ln L$. 

Taylor expanding $\mathcal{L}$ about some point $\Phi_0$ to get:
\begin{align}
\label{eq:TaylorExpand_app}
    \Ld(\Ph)&\approx\Ld_0+\d\Ph^\mu\Ld_\mu+\frac{1}{2}\d\Ph^\mu\d\Ph^\nu\Ld_{\mu\nu},
\end{align}
where $\Ld_0=\Ld(\Ph_0)$, $\d\Ph=\Ph-\Ph_0$, $\Ld_\mu=\partial_\mu\Ld|_{\Ph_0}$ is the gradient of $\Ld$ evaluated at $\Ph_0$, and $\Ld_{\mu\nu}=\partial_\mu\partial_\nu\Ld|_{\Ph_0}$ is the Hessian evaluated at $\Ph_0$. In full generality, $\mu$ and $\nu$ denote derivatives with respect to both $\th$ and $\phi$. However, if we are holding the cosmological parameters fixed, $\d\Ph^\th$ is zero. Hence we can ignore their derivatives and second derivatives in $\Ld_\mu$ and $\Ld_{\mu\nu}$. 

Taking the gradient of \autoref{eq:TaylorExpand_app} with respect to the nuisance parameters (with $\d\Ph$ reduced to $\d\phi$) and setting it to zero allows us to find the minimum of the quadratic approximation to the log-likelihood (i.e. maximum likelihood):
\begin{align}
    \partial_\a\Ld&=\Ld_\a+\frac{1}{2}\left(\d\phi^\b\Ld_{\a\b}+\d\phi^\b\Ld_{\b\a}\right)\\
    &=\Ld_\a+\d\phi^\b\Ld_{\a\b}=0\\
    &\Rightarrow\d\phi^\a=-\sb{\Ld^{\a\b}}^{-1}\Ld_\b.
\end{align}

Taylor expanding in the nuisance parameters space and completing the square allows us to write $\Ld$ as:
\begin{align}
    \Ld&\approx\Ld_0+\d\phi^\a\Ld_\a+\frac{1}{2}\d\phi^\a\d\phi^\b\Ld_{\a\b}\\
    &=\Ld_0+\frac{1}{2}\Ld_{\a\b}\pa{\Ld_\g\sb{\Ld^{\a\g}}^{-1}+\d\phi^\a}\pa{\Ld_\s\sb{\Ld^{\b\s}}^{-1}+\d\phi^\b}-\frac{1}{2}\Ld_\a\left[\Ld^{\a\b}\right]^{-1}\Ld_\b.
\end{align}
The full likelihood is therefore:
\begin{multline}
\label{eq:full_likelihood}
    L\pa{\Phi}\approx\exp\left[-\fr{1}{2}\Ld_0+\fr{1}{4}\Ld_\a\sb{\Ld^{\a\b}}^{-1}\Ld_\b\right]\cdot \\
    \exp\left[-\fr{1}{4}\Ld_{\a\b}\pa{\Ld_\g\sb{\Ld^{\a\g}}^{-1}+\d\phi^\a}\pa{\Ld_\s\sb{\Ld^{\b\s}}^{-1}+\d\phi^\b}\right].
\end{multline}
To obtain the analytically marginalized likelihood $L\pa{\theta}$, we integrate \autoref{eq:full_likelihood} over all $\phi$. In terms of the shifted variable $u^\a\equiv\d\phi^\a+\sb{\Ld^{\a\g}}^{-1}\Ld_\g$, the second part of \autoref{eq:full_likelihood} is of the form $\exp\pa{-\fr{1}{2}u\cdot\Sigma^{-1}\cdot u}$, where $\Sigma^{-1}\equiv\fr{1}{2}\Ld_{\a\b}$. Since $\mathrm{d}^Nu=\mathrm{d}^N\phi$, this allows us to use the Gaussian integral formula:
\begin{equation}
    \int^\infty_{-\infty}\mathrm{d}^Nu\exp\sb{-\fr{1}{2}u\,\Sigma^{-1}u}=(2\pi)^{N/2}\sqrt{\det\Sigma},
\end{equation}
when integrating over the nuisance parameters sub-space. We can now write the (approximated) marginalized likelihood as:
\begin{align}
    L\pa{\theta}&=\exp\left[-\fr{1}{2}\Ld_0+\fr{1}{4}\Ld_\a\sb{\Ld^{\a\b}}^{-1}\Ld_\b\right]\pa{2\pi}^{N/2}\sqrt{\det\pa{2\Ld^{-1}_{\a\b}}},\\
    \Ld\pa{\theta}&=\Ld_0-\fr{1}{2}\Ld_\a\sb{\Ld^{\a\b}}^{-1}\Ld_\b-N\ln\pa{2\pi}-\ln\pa{\det2\Ld_{\a\b}^{-1}}\\
    &=\Ld_0-\fr{1}{2}\Ld_\a\sb{\Ld^{\a\b}}^{-1}\Ld_\b-N\ln\pa{2\pi}-\ln\pa{\fr{1}{\det\fr{1}{2}\Ld_{\a\b}}}\\
    &=\Ld_0-\fr{1}{2}\Ld_\a\sb{\Ld^{\a\b}}^{-1}\Ld_\b+\ln\pa{\det\fr{1}{2}\Ld_{\a\b}}-N\ln\pa{2\pi}.
\end{align}

Exponentiating the last term gives an overall constant factor which becomes irrelevant when we normalize the marginalized likelihood. The remaining term provides us with the recipe for analytic marginalization:

\begin{equation}
    \Ld\pa{\theta}=\Ld_0-\frac{1}{2}\Ld_\a\left[\Ld^{\a\b}\right]^{-1}\Ld_\b+\ln\det\frac{1}{2}\Ld_{\a\b}.
\end{equation}

\section{Analytic Marginalization of a Multivariate Gaussian} 
\label{sec:appendix_b}
In this section, we give a theoretical assessment of how well analytic marginalization could model the true marginalized likelihood. To do that, we will evaluate the marginalized likelihood of a sample likelihood distribution using the analytic marginalization scheme outlined in \ref{eq:analytic_marg} and compare the results to that obtained directly from integration. 

A generic multivariate normal distribution has the form:
\begin{equation}
\label{eq:generic_gaussian}
    L(\bs{x}, \bs{\mu}, \bs{\Sigma})=\frac{1}{(2\pi)^{\frac{k}{2}}\dets^{\frac{1}{2}}}\exp{-\frac{1}{2}(\bs{x}-\bs{\mu})^T\bs{\Sigma}^{-1}(\bs{x}-\bs{\mu})},
\end{equation}
where $\bs{x}=(x_1,...,x_k)^T$ is a $k$-dimensional random vector, $\mu=(\bar{x}_1,...,\bar{x}_k)^T$ is the mean vector of $\bs{x}$, $\bs{\Sigma}$ is the covariance matrix which has inverse
$\bs{\Sigma}^{-1}$ and determinant $\dets$. Since our assessment involves integrating over and taking derivatives with respect to $x_i$, the normalization constant is irrelevant. Furthermore, the mean vector can be eliminated by a change of variable. Therefore, without loss of generality, we can replace \autoref{eq:generic_gaussian} with the following function for our subsequent analysis:
\begin{align}
\label{eq:generic_gaussian_redefine}
    L(\bs{x})&=\exp{-\frac{1}{2}\bs{x}^T\bs{\Sigma}^{-1}\bs{x}}\\
    &=\exp{-\frac{1}{2} \sum_{i,j=1}^k x_i x_j\Sigma^{-1}_{ij}}; \\
    \Ld(\bs{x})&=\sum_{i,j=1}^k x_i x_j\Sigma^{-1}_{ij}.
\end{align}

For this likelihood function, differentiating and integrating over any parameter $x_i$ has the same effect. Hence we can choose to marginalize over $x_k$ to obtain the results for theoretical and analytic marginalizing over one of $k$ dimensions. 

For theoretical marginalization, let $a$ be some constant and $b$ be some constant multiple of $x_i, i\neq k$:
\begin{align}
    L(x_1,...,x_{k-1})&=\int_{-\infty}^\infty\dd x_k \exp{-\frac{1}{2}(a^2x_k^2+2abx_k)}\exp{-\frac{1}{2} \sum_{i,j=1}^{k-1} x_i x_j\Sigma^{-1}_{ij}} \\
    &=\exp{\frac{1}{2}b^2 -\frac{1}{2} \sum_{i,j=1}^{k-1} x_i x_j\Sigma^{-1}_{ij}}\int_{-\infty}^\infty\dd x_k \exp{-\frac{1}{2}(ax_k+b)^2} \\
    &\propto \exp{-\frac{1}{2} \sum_{i,j=1}^{k-1} x_i x_jC_{ij}},
\end{align}
where $C_{ij}$'s are some new constants after the addition of $b^2$.

For analytic marginalization, we evaluate the first and second derivatives of the
log-likelihood with respect to $x_k$ and set $x_k = 0$:
\begin{align}
  \partial_{x_k} \Ld(\mathbf{x})
    &= 2\,\Sigma^{-1}_{kk}\,x_k \;+\; 2\sum_{j \neq k} \Sigma^{-1}_{kj}\,x_j\,,
    \label{eq:gauss-grad} \\[4pt]
  \partial^{2}_{x_k} \Ld(\mathbf{x})
    &= 2\,\Sigma^{-1}_{kk}\,.
    \label{eq:gauss-hess}
\end{align}
Note that the gradient does \emph{not} vanish at $x_k = 0$: the cross-terms
$\Sigma^{-1}_{kj}$ survive, and it is precisely these that generate the shift in
the quadratic form found by direct integration. Substituting
Eqs.~\eqref{eq:gauss-grad}--\eqref{eq:gauss-hess} into \autoref{eq:analytic_marg} gives
\begin{align}
  \Ld(x_1,\dots,x_{k-1})
    &= \sum_{i,j=1}^{k-1} x_i x_j \Sigma^{-1}_{ij}
       \;-\; \frac{1}{2}\,
       \frac{\left( 2\sum_{m \neq k} \Sigma^{-1}_{mk}\, x_m \right)^{\!2}}
            {2\,\Sigma^{-1}_{kk}}
       \;+\; \ln\left( \frac{1}{2}\cdot 2\,\Sigma^{-1}_{kk} \right)
    \label{eq:gauss-marg-long} \\[8pt]
    &= \sum_{i,j=1}^{k-1} x_i x_j
       \underbrace{\left[\, \Sigma^{-1}_{ij}
         - \frac{\Sigma^{-1}_{ik}\,\Sigma^{-1}_{jk}}{\Sigma^{-1}_{kk}} \,\right]}_{\textstyle \equiv\, C_{ij}}
       \;+\; \ln \Sigma^{-1}_{kk}\,.
    \label{eq:gauss-marg}
\end{align}
Exponentiating the log-likelihood $\Ld$ returns the likelihood analytically marginalized over $x_k$. The constant term at the end then becomes a constant multiple.

\begin{equation}
    L(x_1,\dots,x_{k-1}) \propto \exp{-\frac{1}{2} \sum_{i,j=1}^{k-1} x_i x_jC_{ij}}.
\end{equation}

Hence, our preliminary analysis predicts that numerical and analytic marginalization will agree for Gaussian distributions.

\section{Accuracy of Analytic Marginalization for a Non-Gaussian Likelihood}
\label{sec:appendix_c}
The class of likelihood distributions we use has log-likelihood ($\Ld = -2\ln L$) with the functional form:
\begin{equation}
\label{eq:likelihood_def}
    \Ld(x,y)=x'^2+y'^2+(\a x'^2+\b y')^2 \quad \a,\b\in\Re \quad \b\neq0,
\end{equation}
where $x',y'$ are rotations of $x, y$ which allows us to create correlations between these parameters:
\begin{align}
    x'&=x\cos\th+y\sin\th, \\
    y'&=-x\sin\th+y\cos\th.
\end{align}

In the following discussion, $\b$ is set to be a fixed non-zero value such that the distribution does not have the same variance in $x$ and $y$(in which case rotations in the $xy$-plane will be trivial). Some choices of coefficients are (likelihoods illustrated in the bottom panels of \autoref{fig:2d_catalog_marg_y}):
\begin{enumerate}
    \item $\a=\th=0$: Likelihood is an uncorrelated Gaussian distribution;
    \item $\a=0,\th\neq0$: Likelihood is a correlated Gaussian distribution;
    \item $\a\neq0,\th=0$: Likelihood is distorted from the base uncorrelated Gaussian distribution. This shape will be referred to as the \textbf{smiley face} distribution;
    \item $\a\neq0,\th\neq0$: Likelihood is distorted from the base correlated Gaussian distribution. This shape will be referred to as the \textbf{tilted smiley face} distribution;
\end{enumerate}

Let's first consider the case of \autoref{eq:likelihood_def} without rotation ($\a\neq0,\th=0$). In order to obtain $L(x)$, we first integrate the exponential of \autoref{eq:likelihood_def} over all $y$:
\begin{equation}
    L(x) = \int^\infty_{-\infty}\mathrm{d}y\exp\sb{-\frac{1}{2}\pa{x^2 + \underbrace{ \a^2x^4+2\a\b x^2y+\pa{\b^2+1}y^2}_{\textstyle \equiv\, E}}}.
\end{equation}
Here, we isolate $\exp\sb{-x^2/2}$ since it is independent of $y$ and therefore simply a multiplicative factor. Completing the square on the rest of the exponent gives:
\begin{align}
    E&=\pa{\b^2+1}y^2+2\a\b x^2y+\fr{\a^2\b^2}{\b^2+1}x^4-\fr{\a^2\b^2}{\b^2+1}x^4+\a^2x^4 \\
    &=\pa{ \underbrace{ \sqrt{\b^2+1}y+\fr{\a\b}{\sqrt{\b^2+1}} x^2 }_{\textstyle \equiv\, u}}^2+{\frac{\a^2}{\b^2+1}}x^4
\end{align}
The last term in $E$ only depends on $x$, so it, too, becomes a multiplicative factor. Let the $y$-dependent term be $u$ and integrating over $u$ therefore gives:
\begin{align}
	L(x)&=\exp\cb{-\fr{1}{2}\sb{x^2+\frac{\a^2}{\b^2+1}x^4}}\int^\infty_{-\infty}\mathrm{d}u \fr{\exp(-u^2/2)}{\sqrt{\b^2+1}} \\
	&=\sqrt{\fr{2\pi}{\b^2+1}}\exp\cb{-\fr{1}{2}\sb{x^2+\frac{\a^2}{\b^2+1}x^4}}
\end{align}

\begin{equation}
\label{eq:2d_results}
	L(x)\propto\exp\sb{-\fr{1}{2}\pa{x^2+\g x^4}}, \; \g\equiv\frac{\a^2}{\b^2+1}\in\Re^+
\end{equation}
In extension, we can also notice that adding integer multiples of $y$ or $y^2$ to the likelihood function (\autoref{eq:likelihood_def}) simply changes the value of $\g$, the functional form is the same.

To analytically marginalize, substitute \autoref{eq:likelihood_def} into \autoref{eq:analytic_marg}. Marginalizing over $y$ means that only the first and second derivatives of $y$ are relevant. 
\begin{align}
    \Ld(x)&=\pa{x^2+\a^2x^4}-\fr{1}{2}\frac{\pa{2\a\b x^2}^2}{2+2\b^2}+\ln\pa{1+\b^2} \\
    &=x^2+\fr{\a^2}{\b^2+1}x^4+\ln\pa{1+\b^2}
\end{align}
We see here that we have recovered the same functional form for the likelihood as that obtained from direct integration:
\begin{equation}
	L(x)\propto\exp\sb{-\fr{1}{2}\pa{x^2+\g x^4}}
\end{equation}

We also notice here that adding factors of $y$ only introduces constants to the first derivatives, making the second term $(x^2+c)^2$ instead of $x^4$. The cross term adds to $x^2$ and the constant term becomes an overall multiplicative factor. This leaves our conclusion unchanged.

\textbf{When we choose instead to marginalize over $x$}, the analytic scheme is no longer exact, because $x$ enters \autoref{eq:likelihood_def} at fourth order. The second-order expansion underlying \autoref{eq:analytic_marg} discards the $x^4$ term, which is precisely the term responsible for the non-Gaussianity. Expanding about $x=0$ at fixed $y$, the gradient vanishes by symmetry and the Hessian is $\partial^2_x\Ld|_{x=0}=2+4\a\b y$, so that
\begin{equation}
\label{eq:marg_over_x}
    \Ld(y)=\pa{1+\b^2}y^2+\ln\pa{1+2\a\b y},
\end{equation}
is defined only where $1+2\a\b y>0$. The origin of this breakdown is geometric: at fixed $y$, the stationary points of $\Ld$ in $x$ are $x=0$ and $x^2=-\pa{1+2\a\b y}/\pa{2\a^2}$, so once $1+2\a\b y<0$ the point $x=0$ changes from a minimum of $\Ld$ into a local maximum and the conditional distribution becomes bimodal in $x$. The truncated exponent is then an inverted parabola, the Gaussian integral in \autoref{sec:appendix_a} diverges, and $\ln\det\fr{1}{2}\Ld_{\a\b}$ is evaluated at a negative argument. Marginalization over $x$ therefore fails because no quadratic can qualitatively represent a bimodal conditional distribution.

\begin{figure}[ht]
    \centering
    \includegraphics[width=\linewidth]{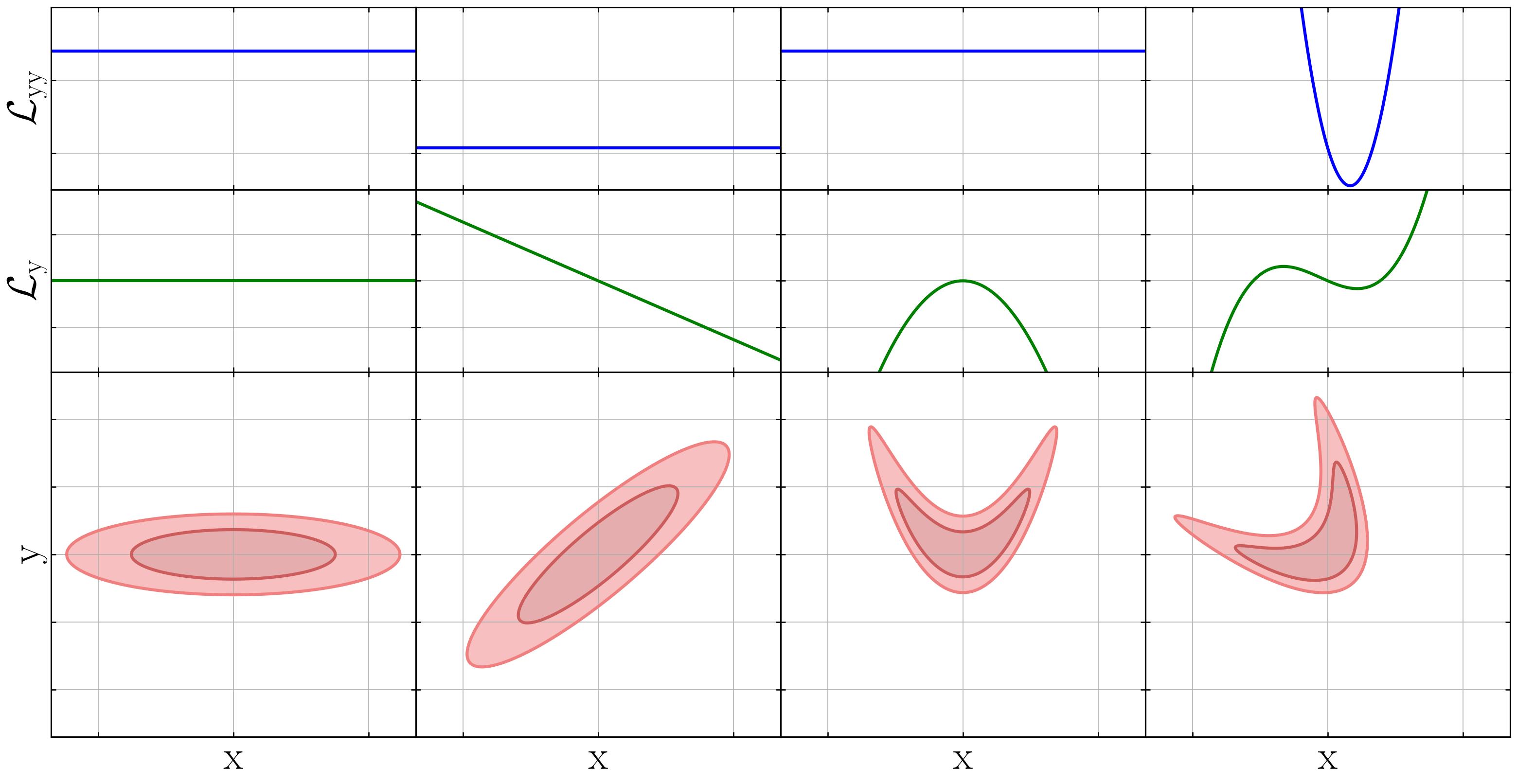}
    \caption{The two derivative functions that analytic marginalization over $y$ requires, for the four test likelihoods outlined in \autoref{eq:likelihood_def}. Each column is one choice of coefficients, all with $\b=4$: from left to right, the uncorrelated Gaussian ($\a=0,\,\th=0$), the correlated Gaussian ($\a=0,\,\th=0.7$), the smiley face ($\a=-4,\,\th=0$) and the tilted smiley face ($\a=-4,\,\th=0.7$). \textbf{Bottom row:} contours of the likelihood $L(x,y)$ in the $xy$-plane. \textbf{Middle row:} the first derivative $\Ld_y\equiv\partial_y\Ld$, evaluated at $y=0$ and plotted against $x$. \textbf{Top row:} the second derivative $\Ld_{yy}\equiv\partial^2_y\Ld$, likewise evaluated at $y=0$. In the first three columns $y$ is a quadratic parameter: $\Ld_{yy}$ is then independent of $x$ and $\Ld_y$ is at most quadratic in $x$. In the tilted smiley face $y$ enters the log-likelihood at fourth order, and the derivatives acquire genuine structure --- $\Ld_y$ becomes cubic and $\Ld_{yy}$ quadratic in $x$. Vertical scales are arbitrary and differ between panels. }
    \label{fig:2d_catalog_derivs_y0}
\end{figure}

We have seen that marginalizing over $y$ is exact while marginalizing over $x$ is not, and we now ask how large the error is in the latter case. Its origin is straightforward: marginalization is the integral $L(\th)=\int\mathrm{d}\p\,e^{-\Ld/2}$ over the parameter $\p$ being marginalized, and analytic marginalization evaluates not this integral but the one obtained by replacing $\Ld$ with its second-order Taylor expansion $\Ld_{\rm quad}$. Writing $\D\Ld\equiv\Ld-\Ld_{\rm quad}$ for the discarded terms,
\begin{equation}
\label{eq:discarded}
    \D\Ld=\fr{1}{6}\Ld_{\p\p\p}\,\d\p^3+\fr{1}{24}\Ld_{\p\p\p\p}\,\d\p^4+\cdots,
\end{equation}
the difference between the two results is
\begin{equation}
\label{eq:err_integral}
    \int^\infty_{-\infty}\mathrm{d}\p\,e^{-\Ld/2}-\int^\infty_{-\infty}\mathrm{d}\p\,e^{-\Ld_{\rm quad}/2}
    =\int^\infty_{-\infty}\mathrm{d}\p\;e^{-\Ld_{\rm quad}/2}\sb{e^{-\D\Ld/2}-1}.
\end{equation}
The bracket in \autoref{eq:err_integral} is the fractional error in the integrand at each value of $\p$, and the exponential in front of it weighs this error. The accuracy of the scheme is therefore not governed by the size of the discarded terms in absolute terms, but only by their size where that weight is appreciable: an error in $\Ld$ at values of $\p$ where the likelihood has already suppressed costs nothing.

To turn this into a criterion we need the range over which the weight is appreciable. Near the expansion point $\Ld_{\rm quad}=\Ld_0+\Ld_\p\,\d\p+\fr{1}{2}\Ld_{\p\p}\,\d\p^2$, and completing the square gives
\begin{equation}
\label{eq:cond_gaussian}
    \exp\left[-\Ld_{\rm quad}/2\right]\propto\exp\sb{-\fr{1}{4}\Ld_{\p\p}\pa{\d\p-\d\hat{\p}}^2},
    \qquad \d\hat{\p}\equiv-\fr{\Ld_\p}{\Ld_{\p\p}},
\end{equation}
a Gaussian whose center is displaced by the gradient but whose width is set by the curvature alone. Comparing \autoref{eq:cond_gaussian} with the standard form $\exp\sb{-\pa{\d\p-\d\hat{\p}}^2/2\s_\p^2}$ identifies
\begin{equation}
\label{eq:cond_width}
    \s_\p^2=\fr{2}{\Ld_{\p\p}},
\end{equation}
the factor of two following from the convention $\Ld=-2\ln L$. Evaluating \autoref{eq:discarded} at the edge of this region, $\d\p\sim\s_\p$, and measuring it against the quadratic term that was retained --- which equals unity there, since $\fr{1}{2}\Ld_{\p\p}\s_\p^2=1$ --- gives the dimensionless measures
\begin{equation}
\label{eq:nongauss_measures}
    \eps_3\equiv\fr{\Ld_{\p\p\p}}{\Ld_{\p\p}^{3/2}},\qquad
    \eps_4\equiv\fr{\Ld_{\p\p\p\p}}{\Ld_{\p\p}^{2}},
\end{equation}
up to numerical factors of order unity. These are the only combinations that can control the error, being the only ones left unchanged by a rescaling of $\p$, and analytic marginalization is exact when $\eps_3=\eps_4=\cdots=0$. This is the error structure characteristic of a Laplace approximation, whose leading corrections are governed by the third and fourth derivatives of the exponent at the expansion point \cite{Tierney01031986}. The same criterion controls the validity of Fisher-matrix forecasts, where a quadratic expansion of the log-likelihood plays an identical role \cite{Vallisneri_2008,Wolz_2012}; expansions that retain the higher derivatives explicitly, while preserving positive-definiteness and normalizability, are constructed in that context \cite{Sellentin_2014}.

Applied to \autoref{eq:likelihood_def} with $\th=0$, the criterion reproduces both behaviors found above. Marginalizing over $y$ gives $\Ld_{yyy}=\Ld_{yyyy}=0$, hence $\eps_3=\eps_4=0$ and the exact result. Marginalizing over $x$ gives $\Ld_{xxx}|_{x=0}=0$ by symmetry but $\Ld_{xxxx}=24\a^2$, so that
\begin{equation}
\label{eq:eps4_smiley}
    \eps_4=\fr{24\a^2}{\pa{2+4\a\b y}^2}.
\end{equation}
While $\eps_4$ is small the marginalized likelihood is merely inaccurate, and controllably so: at $\a=-4$, $\b=4$ the fractional error in $L(y)$ grows from below $1\%$ at $\eps_4\approx0.02$ to $146\%$ at $\eps_4\approx96$. As $\Ld_{xx}\to0$, however, $\eps_4$ diverges, and \autoref{eq:cond_width} shows why: the width $\s_\p$ of the region the integral weights grows without bound, so the discarded quartic term is trusted over an ever larger range of $x$. Beyond that point $\Ld_{xx}<0$, the truncated exponent is an inverted parabola, and the scheme returns no value. The first and second derivatives that \autoref{eq:analytic_marg} requires are shown for all four test distributions in \autoref{fig:2d_catalog_derivs_y0}, where the contrast between the constant $\Ld_{yy}$ of a quadratic parameter and the derivatives of a non-quadratic one is directly visible.

\section{A Fat-Tailed Example: the Bivariate Student-\texorpdfstring{$t$}{t} Distribution}
\label{sec:appendix_studentt}

We consider the bivariate Student-$t$ distribution with
$\nu$ degrees of freedom and scale matrix $\bs{\Sigma}$,
\begin{equation}
\label{eq:studentt_2d}
    L(x,y)=\fr{\Gamma\pa{\fr{\nu+2}{2}}}{\Gamma\pa{\fr{\nu}{2}}\,\nu\pi\,|\bs{\Sigma}|^{1/2}}
    \sb{1+\fr{Q(x,y)}{\nu}}^{-\fr{\nu+2}{2}},
    \qquad
    \bs{\Sigma}=\begin{pmatrix}\sigma_x^2 & \rho\,\sigma_x\sigma_y\\ \rho\,\sigma_x\sigma_y & \sigma_y^2\end{pmatrix},
\end{equation}
where $|\bs{\Sigma}|=\sigma_x^2\sigma_y^2(1-\rho^2)$ and
\begin{equation}
\label{eq:studentt_Q}
    Q(x,y)=(x,\,y)\,\bs{\Sigma}^{-1}(x,\,y)^T
    =\fr{1}{1-\rho^2}\pa{\fr{x^2}{\sigma_x^2}-\fr{2\rho\,xy}{\sigma_x\sigma_y}+\fr{y^2}{\sigma_y^2}}.
\end{equation}
The corresponding log-likelihood is
\begin{equation}
\label{eq:studentt_logL}
    \Ld(x,y)=-2\ln L(x,y)=(\nu+2)\ln\sb{1+\fr{Q(x,y)}{\nu}}+\text{const.}
\end{equation}
In the limit $\nu\to\infty$, $\Ld\to Q$ and we recover the Gaussian case discussed above. For finite
$\nu$, $\Ld$ grows only logarithmically in both $x$ and $y$, so neither parameter is quadratic
parameter following the definition in \autoref{sec:overview}. We marginalize over $y$ and consider the uncorrelated ($\rho=0$) and correlated ($\rho\neq0$) cases respectively. In both cases, we compare the
exact marginal, obtained by direct integration, with the result of analytic marginalization via \autoref{eq:analytic_marg}.

The analytic result depends on the point $y_*$ about which $\Ld$ is expanded in $y$. We consider two choices:
\begin{enumerate}[noitemsep]
    \item a fixed fiducial point, $y_*=0$, as in the Gaussian example above;
    \item the conditional maximum of the likelihood, $y_*=\hat{y}(x)$, defined by
    $\partial_y\Ld\,|_{y=\hat{y}}=0$ at each $x$.
\end{enumerate}
For the bivariate Student-$t$, $\hat{y}(x)=\rho\,(\sigma_y/\sigma_x)\,x$, so the two choices
coincide when $\rho=0$.

It is convenient to define the dimensionless variables
\begin{equation}
\label{eq:studentt_uw}
    w\equiv\fr{x^2}{\nu\sigma_x^2},
    \qquad
    u\equiv\fr{x^2}{\nu\sigma_x^2\pa{1-\rho^2}}=\fr{w}{1-\rho^2}.
\end{equation}

\subsection{Uncorrelated case (\texorpdfstring{$\rho=0$}{rho = 0})}

\paragraph{Exact marginalization.}
Integrating \autoref{eq:studentt_2d} over $y$ gives a univariate Student-$t$ with the same $\nu$ and
scale $\sigma_x$:
\begin{align}
    L(x)&=\int_{-\infty}^{\infty}\dd y\,L(x,y)
    =\fr{\Gamma\pa{\fr{\nu+1}{2}}}{\Gamma\pa{\fr{\nu}{2}}\sqrt{\nu\pi}\,\sigma_x}\pa{1+w}^{-\fr{\nu+1}{2}},
    \nonumber\\
    \Ld(x)&=(\nu+1)\ln\pa{1+w}+\text{const.}
    \label{eq:studentt_exact}
\end{align}
Relative to the joint log-likelihood, the prefactor of the logarithm drops from $\nu+2$ to $\nu+1$.

\paragraph{Derivatives.}
With $\rho=0$, $\hat{y}=0$ and
\begin{equation}
\label{eq:studentt_deriv_rho0}
    \Ld_0=(\nu+2)\ln\pa{1+w}+\text{const.},
    \qquad
    \Ld_y=0,
    \qquad
    \Ld_{yy}=\fr{2(\nu+2)}{\nu\sigma_y^2}\,\fr{1}{1+w}>0 .
\end{equation}

\paragraph{Analytic marginalization.}
Substituting into \autoref{eq:analytic_marg} gives
\begin{equation}
\label{eq:studentt_ana_rho0}
    \Ld(x)=\underbrace{(\nu+2)\ln\pa{1+w}}_{\Ld_0}\;\underbrace{-\;\ln\pa{1+w}}_{\ln\frac{1}{2}\Ld_{yy}}+\text{const.}
    =(\nu+1)\ln\pa{1+w}+\text{const.},
\end{equation}
which has exactly the $x$-dependence of \autoref{eq:studentt_exact}. The gradient term vanishes, and
the log-determinant term supplies exactly the $-\ln(1+w)$ needed to lower the prefactor from
$\nu+2$ to $\nu+1$. Analytic marginalization is therefore exact for this distribution, even though
$y$ is not a Gaussian parameter.

\subsection{Correlated case (\texorpdfstring{$\rho\neq0$}{rho != 0})}

\paragraph{Exact marginalization.}
Completing the square in $y$ gives
\begin{equation}
    Q\pa{x,\hat{y}+t}=\fr{x^2}{\sigma_x^2}+\fr{t^2}{\sigma_y^2\pa{1-\rho^2}}.
\end{equation}
Integrating over $t\in(-\infty,\infty)$ returns exactly \autoref{eq:studentt_exact}: the exact marginal
is independent of both $\rho$ and $\sigma_y$. In terms of $u$,
\begin{equation}
\label{eq:studentt_exact_u}
    \Ld(x)=(\nu+1)\ln\sb{1+\pa{1-\rho^2}u}+\text{const.}
\end{equation}

\paragraph{Derivatives at $y_*=0$.}
\begin{align}
    \Ld_0&=(\nu+2)\ln\pa{1+u}+\text{const.}, \label{eq:studentt_L0_y0}\\
    \Ld_y&=-\fr{2(\nu+2)\,\rho\,x}{\nu\,\sigma_x\sigma_y\pa{1-\rho^2}}\,\fr{1}{1+u}, \label{eq:studentt_Ly_y0}\\
    \Ld_{yy}&=\fr{2(\nu+2)}{\nu\,\sigma_y^2\pa{1-\rho^2}}\,\fr{1+\pa{1-2\rho^2}u}{\pa{1+u}^2}. \label{eq:studentt_Lyy_y0}
\end{align}
Unlike the uncorrelated case, the gradient does not vanish. The curvature also changes sign when
$\rho^2>1/2$, at
\begin{equation}
\label{eq:studentt_xcrit}
    x_\mathrm{crit}=\sigma_x\sqrt{\fr{\nu\pa{1-\rho^2}}{2\rho^2-1}},
    \qquad |\rho|>\fr{1}{\sqrt{2}}.
\end{equation}
For $|x|>x_\mathrm{crit}$, the Gaussian integral underlying \autoref{eq:analytic_marg} diverges and
$\ln\det\fr{1}{2}\Ld_{yy}$ is undefined. Whether the breakdown occurs depends only on $\rho$;
$\nu$ sets its location, $x_\mathrm{crit}\propto\sqrt{\nu}\,\sigma_x$. For example,
$x_\mathrm{crit}\simeq2.54\,\sigma_x$ for $\nu=5$, $\rho=0.8$. In the Gaussian limit
$\nu\to\infty$, $\Ld_{yy}\to2/\sb{\sigma_y^2(1-\rho^2)}$, which is constant and positive, and no
breakdown occurs.

\paragraph{Derivatives at $y_*=\hat{y}(x)$.}
Since $Q(x,\hat{y})=x^2/\sigma_x^2$,
\begin{equation}
\label{eq:studentt_deriv_yhat}
    \Ld_0=(\nu+2)\ln\pa{1+w}+\text{const.},
    \qquad
    \Ld_y=0,
    \qquad
    \Ld_{yy}=\fr{2(\nu+2)}{\nu\,\sigma_y^2\pa{1-\rho^2}}\,\fr{1}{1+w}>0 .
\end{equation}
These are identical to \autoref{eq:studentt_deriv_rho0} up to the $x$-independent factor
$(1-\rho^2)^{-1}$ in $\Ld_{yy}$.

\paragraph{Analytic marginalization at $y_*=0$.}
Substituting Eqs.~\eqref{eq:studentt_L0_y0}--\eqref{eq:studentt_Lyy_y0} into
\autoref{eq:analytic_marg} gives
\begin{equation}
\label{eq:studentt_ana_y0}
    \Ld(x)=\nu\ln\pa{1+u}+\ln\sb{1+\pa{1-2\rho^2}u}
    -\fr{(\nu+2)\,\rho^2u}{1+\pa{1-2\rho^2}u}+\text{const.},
\end{equation}
which differs from the exact result, \autoref{eq:studentt_exact_u}. It reduces to the exact result
when $\rho\to0$. In the Gaussian limit $\nu\to\infty$ it reduces to $x^2/\sigma_x^2$, the correct
Gaussian marginal. Expanding about $x=0$ shows that the error is already present at quadratic
order:
\begin{equation}
\label{eq:studentt_smallx}
    \Ld_{\rm ana}(x)-\Ld_{\rm exact}(x)=-3\rho^2u+\Od\pa{u^2}.
\end{equation}
Equivalently, the coefficients of $x^2$ are
\begin{equation}
\label{eq:studentt_curvature}
    \fr{(\nu+1)-(\nu+4)\rho^2}{\nu\sigma_x^2\pa{1-\rho^2}}\;\;(\text{analytic, }y_*=0)
    \qquad\text{vs.}\qquad
    \fr{\nu+1}{\nu\sigma_x^2}\;\;(\text{exact}).
\end{equation}
The analytically marginalized likelihood is therefore too broad at its peak, by an amount that
vanishes as $\nu\to\infty$. For $\rho^2>(\nu+1)/(\nu+4)$, the coefficient becomes negative and $x=0$
is no longer the maximum of the marginalized likelihood.

\paragraph{Analytic marginalization at $y_*=\hat{y}(x)$.}
Substituting \autoref{eq:studentt_deriv_yhat} into \autoref{eq:analytic_marg} gives
\begin{equation}
\label{eq:studentt_ana_yhat}
    \Ld(x)=(\nu+2)\ln\pa{1+w}-\ln\pa{1+w}+\text{const.}=(\nu+1)\ln\pa{1+w}+\text{const.},
\end{equation}
which again matches the exact result for all $x$, all $\rho\in(-1,1)$ and all $\nu$. The mechanism is
the same as in the uncorrelated case.

\paragraph{Normalization.}
In all exact cases above, agreement holds up to an $x$-independent constant. If the $-N\ln(2\pi)$
term dropped in \autoref{eq:analytic_marg} is restored, the constant can be computed
explicitly:
\begin{equation}
\label{eq:studentt_offset}
    \Ld_{\rm ana}(x)-\Ld_{\rm exact}(x)=-2\ln\sb{\fr{\Gamma\pa{\fr{\nu+2}{2}}}{\Gamma\pa{\fr{\nu+1}{2}}}\sqrt{\fr{2}{\nu+2}}}
    \equiv\Delta C(\nu),
\end{equation}
with $\Delta C=0.35,\ 0.24,\ 0.13,\ 0.048$ for $\nu=3,\ 5,\ 10,\ 30$, and $\Delta C\to0$ as
$\nu\to\infty$. This offset is the error of the Laplace approximation to the $y$-integral. It does
not affect the shape of the normalized marginal posterior.

\begin{table}[h]
\centering
\begin{tabular}{p{5.0cm}p{3.5cm}p{6.0cm}}
\hline
Case & $\Ld(x)$ (up to a constant) & Exactness \\
\hline
Exact marginal (all $\rho$) & $(\nu+1)\ln(1+w)$ & reference \\
Analytic, $\rho=0$ & $(\nu+1)\ln(1+w)$ & yes \\
Analytic, $\rho\neq0$, $y_*=\hat{y}(x)$ & $(\nu+1)\ln(1+w)$ & yes \\
Analytic, $\rho\neq0$, $y_*=0$ & \autoref{eq:studentt_ana_y0} & no: $-3\rho^2u+\Od(u^2)$; undefined for $|x|>x_\mathrm{crit}$ if $|\rho|>1/\sqrt{2}$ \\
\hline
\end{tabular}
\caption{Summary of exact and analytic marginalization over $y$ for the bivariate Student-$t$
distribution, \autoref{eq:studentt_2d}. Here $w=x^2/(\nu\sigma_x^2)$ and $u=w/(1-\rho^2)$.}
\label{tab:studentt_summary}
\end{table}

\subsection{The Gaussian predicted by each expansion point}
\label{sec:appendix_studentt_geometry}

\begin{figure}[t]
    \centering
    \includegraphics[width=\linewidth]{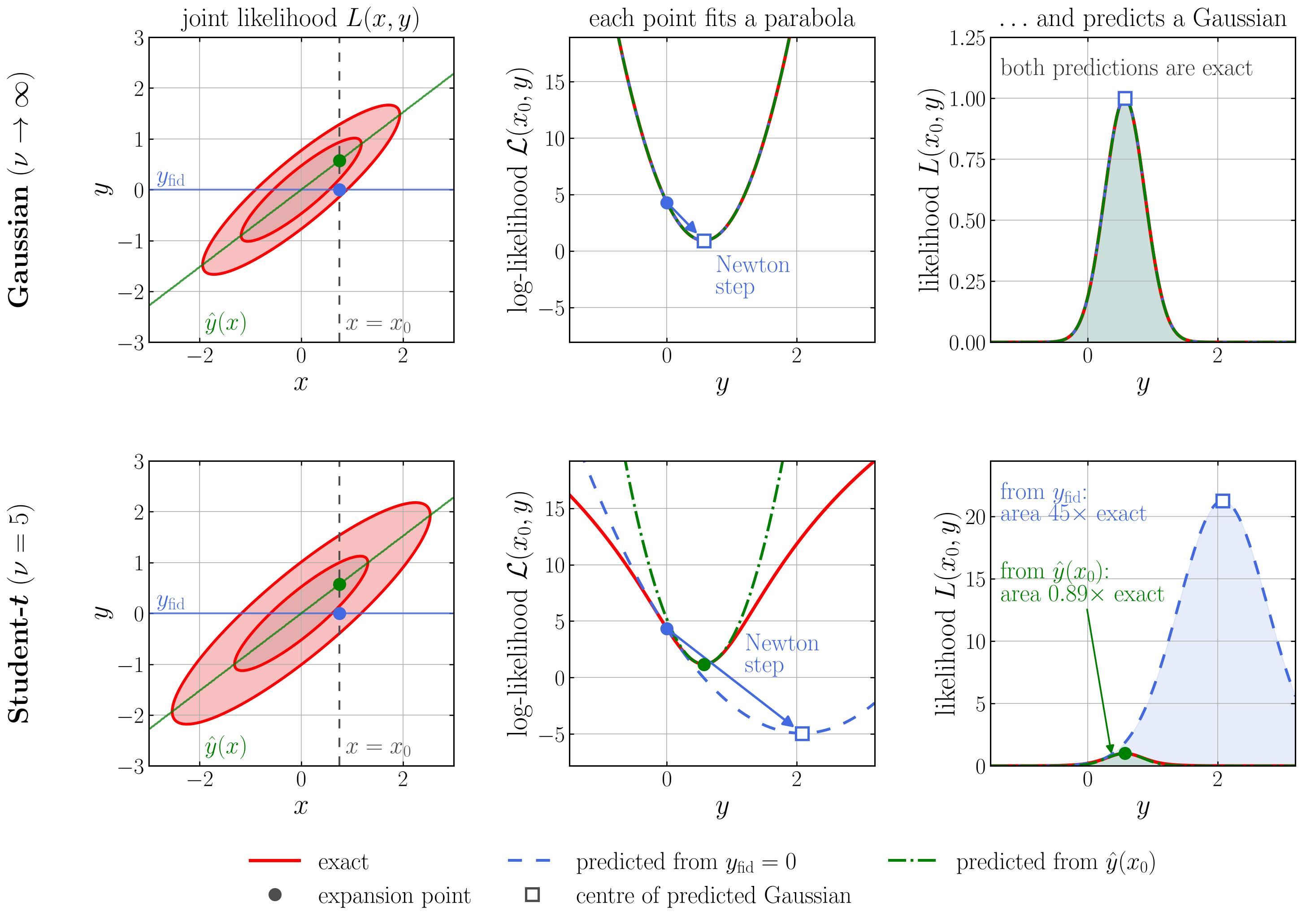}
    \caption{Gaussians predicted by the two expansion points, the fiducial value $y_{\rm fid}=0$ (blue dashed) and the conditional maximum $\hat y(x_0)$ (green dash-dotted), at the slice $x_0=0.75$ of the tilted likelihood ($\a=0$, $\b=4$, $\th=0.7$). \textbf{Top row:} the Gaussian limit, $\nu\to\infty$, where both predictions coincide with the exact slice. \textbf{Bottom row:} the Student-$t$ distribution with $\nu=5$. \textbf{Left column:} 68\% and 95\% contours of $L(x,y)$, with the slice $x=x_0$ (black dashed), the two choices of expansion point (thin solid lines), and their values on the slice (dots). \textbf{Middle column:} the exact log-likelihood along the slice (red) and the parabola $\Ld_{\rm quad}$ fitted at each expansion point. The arrow is the Newton step of \autoref{eq:newton_step} from $y_{\rm fid}$ to the center of its predicted Gaussian (open square); for $\hat y(x_0)$ the center is the expansion point itself. \textbf{Right column:} the exact slice $L(x_0,y)$ (red) and the predicted Gaussians $\exp\spa{-\Ld_{\rm quad}/2}$, normalized to the exact peak in each row. The area under each Gaussian is the value that analytic marginalization assigns to $L(x_0)$.}
    \label{fig:schematic_expansion_point}
\end{figure}

\autoref{fig:schematic_expansion_point} compares the Gaussians predicted by the two expansion points of \autoref{sec:expansion_point} at the slice $x_0=0.75$ of the tilted likelihood of \autoref{sec:heavy_tails} ($\a=0$, $\b=4$, $\th=0.7$, corresponding to $\rho\approx0.89$), in the Gaussian limit (top row) and for the Student-$t$ distribution with $\nu=5$ (bottom row). For $\nu=5$, this slice lies inside $x_{\rm crit}\approx1.07$, so both predictions exist.

In the Gaussian limit, $\Ld_{yy}$ is the same everywhere along the slice, so the parabola fitted at either expansion point is $\Ld$ itself. The Newton step from $y_{\rm fid}$ lands exactly on $\hat y(x_0)$, and both expansion points predict the exact Gaussian.

For the Student-$t$ distribution, the prediction from $\hat y(x_0)\approx0.57$ (green) still sits on the peak of the slice: the slope vanishes there and the parabola matches the curvature of $\Ld$ at its minimum. Its area is $0.89$ times the exact one, the constant offset of \autoref{eq:studentt_offset}.

The prediction from $y_{\rm fid}=0$ (blue) is made in the tail of the slice, where $\Ld$ flattens. The parabola fitted there is too flat, so the predicted Gaussian is $2.4$ times wider than the one from $\hat y(x_0)$. The large slope carries the Newton step to $y_\ast\approx2.1$, past the peak, and the minimum of the parabola lies $6.1$ below that of $\Ld$, so the Gaussian is also $e^{6.1/2}\approx21$ times taller. Its area, and hence the analytic $L(x_0)$, is $\approx45$ times the exact value. As $x_0\to x_{\rm crit}$, $\Ld_{yy}(x_0,0)\to0$ and this overshoot diverges, as seen in \autoref{fig:heavy_tail_catalog}. Comparing the two rows, the overshoot is caused by the heavy tail, not by the fiducial expansion point alone.

\end{document}